\documentclass[11pt,a4paper]{article}
\usepackage[T1]{fontenc}
\usepackage{lmodern,amsmath,amssymb,amsthm,mathtools,microtype}
\usepackage[hmargin=26.7mm,top=22.6mm,bottom=25mm,footskip=10mm]{geometry}
\usepackage{xcolor}
\usepackage{needspace}
\usepackage[hidelinks,
  pdftitle={(Convex) order restored: Gatheral's conjecture in uncorrelated models},
  pdfauthor={Vladimir Lucic}]{hyperref}

\newtheorem{theorem}{Theorem}[section]
\newtheorem{lemma}[theorem]{Lemma}
\newtheorem{corollary}[theorem]{Corollary}
\newtheorem{proposition}[theorem]{Proposition}
\theoremstyle{remark}
\newtheorem{remark}[theorem]{Remark}

\DeclareMathOperator{\sinhc}{sinhc}
\newcommand{\E}{\mathbb E}
\newcommand{\Prob}{\mathbb P}
\newcommand{\R}{\mathbb R}

\newcommand{\dd}{\mathop{}\!\mathrm{d}}
\newcommand{\one}{\mathbf 1}
\newcommand{\cF}{\mathcal F}
\newcommand{\cG}{\mathcal G}
\newcommand{\Cov}{\operatorname{Cov}}
\newcommand{\Law}{\operatorname{Law}}
\newcommand{\LV}{\mathrm{LV}}
\newcommand{\lecx}{\preceq_{\mathrm{cx}}}
\newcommand{\eqlaw}{\stackrel{\mathrm{law}}{=}}
\newcommand{\given}{\mid}

\begin{document}
\setlength{\abovedisplayskip}{8pt plus 2pt minus 4pt}
\setlength{\belowdisplayskip}{8pt plus 2pt minus 4pt}
\setlength{\belowdisplayshortskip}{5pt plus 2pt minus 2pt}

\begin{center}
{\Large\bfseries (Convex) Order Restored:\\[4pt]
  Gatheral's Conjecture in Uncorrelated Models\par}
\vspace{8pt}
{\large Vladimir Lucic\par}
Imperial College London\par
\href{mailto:vlucic@ic.ac.uk}{vlucic@ic.ac.uk}\par
\vspace{2pt}
{\small 30 December 2026\par}
\end{center}

\begin{abstract}
We consider Gatheral's conjecture for uncorrelated
stochastic volatility models, in which the
variance process is independent of the Brownian
motion driving the underlying asset. It is well
known that in these models implied volatility is
U-shaped in log-forward moneyness. Somewhat
surprisingly, the same does not necessarily hold
for local volatility. Under mild regularity
conditions, our main result shows that Gatheral's
conjecture holds if, at almost every maturity, the
local volatility slice is U-shaped for every
rescaling \(\alpha V\), \(\alpha>0\), of the
variance.
We verify Gatheral's conjecture for the
uncorrelated Heston model without imposing the
Feller condition and prove strict inequality for
calls on integrated variance at every positive
strike and maturity. We also use our result to
shed some more light on the counterexample of
Beiglb\"ock, Friz and Sturm.
\end{abstract}
{\small\noindent\textit{Keywords.}
Gatheral's conjecture, convex order, local
volatility, Heston model, options on variance.\par}

\section{Introduction}

Gatheral \cite{Gatheral2005} put forward the
conjecture that local volatility gives the
lowest price of a volatility option among
diffusive models calibrated to the same
European option prices. In his book
\cite[p.~155]{Gatheral2006}, he introduces
the corresponding claim for options on
realised variance with the words ``it has
been conjectured''.
Beiglb\"ock, Friz and Sturm
\cite[Conjecture~1]{BeiglbockFrizSturm2011}
formulated the conjecture for all convex payoffs
of integrated variance as the inequality
\begin{equation}\label{eq:conj}
I_T^{\LV}\lecx I_T,
\end{equation}
where $\lecx$ denotes convex order and $I_T$ and $I_T^{\LV}$ are the integrated variances
of the stochastic volatility model and its local-volatility projection.

Jensen's inequality suggests why the
conjecture is plausible. At each fixed time
the projection replaces instantaneous variance
by its conditional mean given the spot, so
the instantaneous variances of the two models
are in convex order. The order at a fixed time,
however, does not suffice, as the law of the
integral over time depends on the joint law
of the variances at different times.
Beiglb\"ock, Friz and Sturm
\cite{BeiglbockFrizSturm2011}
disproved the conjecture with a two-regime model
whose variance path is independent of the spot
Brownian motion. In Heston with perfect
negative spot--variance correlation, Lucic
\cite[Theorem~3.3]{LucicRevisited} established
the strict reverse order.
Under their regularity assumptions,
Al\`os, Bur\'es and Lucic
\cite[Theorem~2.1]{ABL} give two short-maturity
criteria for refuting the conjecture. In the
rough case, if $\rho^2>(2H+3)/4$, the local
model gives the higher price for the call
with strike $\E I_T$ for all sufficiently
short maturities. Here $H\in(0,\frac12)$ is
the Hurst index and $\rho$ the correlation
between the drivers. In the Markovian case
with $|\rho|=1$,
part~(ii) gives a sufficient condition on the variance
coefficients and their derivatives at $v_0$ for
$\E[I_T^2]<\E[(I_T^{\LV})^2]$.

The question is then which models satisfy \eqref{eq:conj}. We give a sufficient condition
in models with independent variance and spot drivers, and verify it for uncorrelated
Heston.
In the remainder of this section, we informally outline the main ideas and steps of our
approach, deferring the full rigour to later
sections.

Write $V_t$ for instantaneous variance, and put
$I_t:=\int_0^t V_s\dd s$ and
$m_t(i):=\E[V_t\given I_t=i]$.
Our key condition, made precise in
Section~\ref{sec:shape}, is that
\begin{equation}\label{eq:mono}
i\mapsto m_t(i)\quad
\text{is nondecreasing on }(0,\infty),
\qquad t\in(0,T].
\end{equation}
Lee
\cite[Proposition~4.4]{Lee} showed that in his
uncorrelated diffusion model the
local volatility slice is U-shaped if
\eqref{eq:mono} holds.
Our Theorem~\ref{thm:shape} shows that
\eqref{eq:mono} holds if and only if the
local volatility slice is U-shaped for every
positive rescaling of the variance process.
Under the technical conditions of
Theorem~\ref{thm:order}, the convex order
in \eqref{eq:conj} follows if \eqref{eq:mono}
holds at almost every maturity.

Our argument for establishing \eqref{eq:conj} builds on
the method introduced in \cite{LucicRevisited}. Let $X$ be the log
spot and $\lambda(t,k):=\E[V_t\given X_t=k]$
the local variance. For this informal argument,
suppose the local model has a smooth pricing
function $U(t,k,i)$ for a nondecreasing convex
payoff $\Phi$ of integrated variance, given
log spot $k$ and accumulated variance $i$ at
time $t$.
Formally, It\^o's formula for $U(t,X_t,I_t)$ gives
\[
\E[\Phi(I_T)]-\E[\Phi(I_T^{\LV})]
  =\int_0^T\E\big[(V_t-\lambda(t,X_t))\,H(t,X_t,I_t)\big]\dd t,\qquad
H:=\tfrac12(U_{kk}-U_k)+U_i.
\]
Under independence, we have \mbox{$\E[V_t\given I_t]=\E[V_t\given I_t,X_t]$}.
Conditioning both sides on $X_t$ gives \mbox{$\E[m_t(I_t)\given X_t]=\lambda(t,X_t)$}.
Thus the integrand above becomes
\[
\begin{aligned}
\E\big[(V_t-\lambda(t,X_t))\,H(t,X_t,I_t)\big]
  &=\E\Big[\E\big[(V_t-\lambda(t,X_t))\,H(t,X_t,I_t)\bigm| I_t,X_t\big]\Big]\\
  &=\E\big[(m_t(I_t)-\lambda(t,X_t))\,H(t,X_t,I_t)\big]\\
  &=\E\big[\Cov\big(m_t(I_t),H(t,X_t,I_t)\bigm| X_t\big)\big].
\end{aligned}
\]
Convexity of $\Phi$ makes $H$ nondecreasing in $i$.
By \eqref{eq:mono} and Chebyshev's covariance
inequality, the conditional covariance is
nonnegative, so the integral is nonnegative.
In Section~\ref{sec:order} we prove
Theorem~\ref{thm:order} by approximating the
local variance from below and passing to the
limit on bounded log-spot intervals.
Proposition~\ref{prop:strict} gives sufficient
conditions for strict inequality at a fixed
positive strike.

Section~\ref{sec:heston} applies the comparison
to uncorrelated Heston.
Theorem~\ref{thm:cir} gives $m_t'(i)>0$ for
every $t,i>0$. Under the Feller condition,
log-concavity of the density of $I_t$ explains
the monotonicity. Below the Feller threshold,
log-concavity can fail. Appendix~\ref{app:mono}
shows that the initial variance and the constant
term in the drift both contribute positively to
$m_t'(i)$. For the first contribution, we show
that an exponentially weighted integral of the
density of $I_t$ remains log-concave even when
the density itself does not.
For the second, we combine a maximisation
argument with a covariance identity and a
scaling relation. Interestingly, Chebyshev's
covariance inequality enters our argument a
second time, now in a discrete, weighted form.
Corollary~\ref{cor:heston}
gives the strict call-price inequality
\[
\E[(I_T^{\LV}-K)^+]<\E[(I_T-K)^+]\qquad\text{for every }T>0\text{ and }K>0.
\]
By the argument of Renault and Touzi
\cite{RT}, independence gives a symmetric
implied-volatility smile with its minimum at
the money. In the independent-coin example of
Beiglb\"ock, Friz and Sturm
\cite{BeiglbockFrizSturm2011},
the local volatility slices are inverted
during the last period, as shown in
Section~\ref{sec:coin}.

\section{Local-volatility shape and the conditional mean}\label{sec:shape}

Assume zero dividends and interest rates, and let $S_0=1$. Let $W$ be a Brownian motion
and $V$ a nonnegative process measurable with respect to $\mathcal B([0,T])\otimes\cG$,
where the $\sigma$-field $\cG$ is independent of $W$.
Let $(\cF_t)$ be the smallest filtration
satisfying the usual conditions and containing
$(\cG\vee\cF_t^W)$, where $(\cF_t^W)$ is the
natural filtration of $W$. Independence of
$\cG$ and $W$ ensures that $W$ remains an
$(\cF_t)$-Brownian motion. Since
$\cG\subset\cF_0$, joint measurability with
respect to $\mathcal B([0,T])\otimes\cG$
makes $V$ progressively measurable.
Assume $I_T<\infty$ almost surely.

For $\alpha>0$, let $X^{(\alpha)}$ be the log spot of the stochastic-volatility model
with instantaneous variance $\alpha V_t$:
\[
X_t^{(\alpha)}:=-\frac\alpha2I_t
+\sqrt\alpha\int_0^t\sqrt{V_s}\dd W_s,\qquad
S_t^{(\alpha)}:=\exp(X_t^{(\alpha)}).
\]
Write $X_t:=X_t^{(1)}$. Fix $t\in(0,T]$ with
$I_t>0$ almost surely and $\E V_t<\infty$.
Let $\mu_t$ be the law of $I_t$ and take any
Borel version $m_t$ of
$i\mapsto\E[V_t\given I_t=i]$.
At this maturity, we interpret \eqref{eq:mono}
as requiring $m_t(x)\le m_t(y)$ for
$(\mu_t\otimes\mu_t)$-almost every
$(x,y)\in D$, where
\begin{equation}\label{eq:ordered-pairs}
 D:=\{(x,y)\in\R^2:0<x<y\}.
\end{equation}
The local variance is
\[
\lambda_\alpha(t,k):=\alpha\,
\E[V_t\given X_t^{(\alpha)}=k].
\]
We call a function of log-forward moneyness $k$
U-shaped when it is even and
nondecreasing~in~$|k|$.

Conditional on $\cG$, $X_t^{(\alpha)}$ is
Gaussian with mean $-\alpha I_t/2$ and variance
$\alpha I_t$. This conditional law depends
on $\cG$ only through $I_t$, so
$X_t^{(\alpha)}$ and $V_t$ are conditionally
independent given $I_t$, hence
\begin{equation}\label{eq:condmean}
\E[V_t\given I_t,X_t^{(\alpha)}]=\E[V_t\given I_t]=m_t(I_t).
\end{equation}
The tower property and Bayes' formula give,
for $\alpha>0$ and $k\ne0$,
\begin{equation}\label{eq:bayes}
\frac{\lambda_\alpha(t,k)}\alpha
  =\frac{\int m_t(i)w_{\alpha,k}(i)\,\mu_t(\dd i)}
  {\int w_{\alpha,k}(i)\,\mu_t(\dd i)},\qquad
w_{\alpha,k}(i):=i^{-1/2}
e^{-\alpha i/8-k^2/(2\alpha i)},\quad i>0.
\end{equation}
Indeed, given $I_t=i$, the density of
$X_t^{(\alpha)}$ at $k$ is
$e^{-k/2}w_{\alpha,k}(i)/\sqrt{2\pi\alpha}$.
For $k\ne0$,
$0<w_{\alpha,k}(i)\le\sqrt{\alpha/e}/|k|$.
Since $\int m_t\,\dd\mu_t=\E V_t<\infty$,
both integrals in \eqref{eq:bayes} are finite
and the denominator is positive, giving \eqref{eq:bayes}.
This version is even and, by dominated
convergence, continuous for $k\ne0$.
At $k=0$, both integrals may diverge since
$w_{\alpha,0}(i)\sim i^{-1/2}$ as $i\downarrow0$.
If $I_t$ is bounded away from zero, dominated
convergence extends \eqref{eq:bayes} continuously
to $k=0$.
The law of $X_t^{(\alpha)}$ is equivalent to
Lebesgue measure, since its density is positive
and finite for $k\ne0$. Thus the local
volatility $\sqrt{\lambda_\alpha(t,\cdot)}$
admits a U-shaped version if and only if
\eqref{eq:bayes} is nondecreasing for $k>0$.
Indeed, continuity extends monotonicity from
a full-measure set to $(0,\infty)$. Conversely,
an even nonnegative function nondecreasing
for $k>0$ has a finite right limit at zero. We can assign
this value at zero since the law has no atom
there.

\Needspace{9\baselineskip}
\begin{theorem}\label{thm:shape}
At a fixed maturity $t>0$ under the assumptions above, the following are equivalent.
\begin{enumerate}
\item\label{it:mono}
  $m_t(x)\le m_t(y)$ for
  $(\mu_t\otimes\mu_t)$-almost every
  $(x,y)\in D$, where $D$ is defined in
  \eqref{eq:ordered-pairs}.
\item\label{it:scales}
  For every $\alpha>0$ the local volatility
  slice admits a U-shaped version.
\item\label{it:sequence}
  For some sequence $\alpha_n\to\infty$
  the local volatility slice admits a U-shaped
  version at each scale $\alpha_n$.
\end{enumerate}
If these conditions hold and $m_t$ is not
$\mu_t$-almost everywhere constant, the version
of $\lambda_\alpha$ in \eqref{eq:bayes} satisfies
$\partial_k\lambda_\alpha(t,k)>0$ for every
$\alpha>0$ and $k>0$.
\end{theorem}

\begin{proof}
\emph{\ref{it:scales}$\Rightarrow$\ref{it:sequence}} is immediate.

\emph{\ref{it:mono}$\Rightarrow$\ref{it:scales}.}
We adapt the argument of
Lee~\cite[Proposition~4.4]{Lee}. Fix $\alpha>0$.
For $k\ne0$ we have
\[
 \partial_k w_{\alpha,k}(i)
 =-\frac{k}{\alpha i}w_{\alpha,k}(i),\qquad
 \frac{w_{\alpha,k}(i)}{i}
 \le\left(\frac{3\alpha}{e k^2}\right)^{3/2}.
\]
The bound is locally uniform in $k\ne0$.
Since $m_t\in L^1(\mu_t)$, dominated convergence
allows us to differentiate both integrals in
\eqref{eq:bayes} and gives continuous
derivatives there. For $k>0$, normalise
$w_{\alpha,k}\dd\mu_t$ to a probability
measure $\pi$ and let $Z,Z'$ be independent
with law $\pi$. The quotient rule gives
\begin{equation}\label{eq:slice-der}
 \partial_k\lambda_\alpha(t,k)
 =-k\Cov_\pi\big(m_t(Z),Z^{-1}\big)
 =\frac{k}{2}\E\Big[(m_t(Z')-m_t(Z))
 \Big(\frac1Z-\frac1{Z'}\Big)\Big].
\end{equation}
Since $\pi$ and $\mu_t$ are equivalent,
\ref{it:mono} makes the integrand
nonnegative almost surely on $\{Z<Z'\}$ and,
by symmetry, on $\{Z>Z'\}$. It vanishes on
the diagonal. Thus \eqref{eq:bayes} is
nondecreasing for $k>0$, proving~%
\ref{it:scales}. Unless $m_t$ is constant
$\mu_t$-almost everywhere, the event
$\{m_t(Z)\ne m_t(Z')\}$ has positive
probability. The integrand is strictly positive
almost surely on this event, so
$\partial_k\lambda_\alpha(t,k)>0$ for all $k>0$.

\emph{\ref{it:sequence}$\Rightarrow$\ref{it:mono}.}
In~\ref{it:sequence}, choose U-shaped
versions of
$\lambda_{\alpha_n}(t,\cdot)$ and set
\[
  Y_n:=-\frac{2X_t^{(\alpha_n)}}{\alpha_n}
  =I_t-\frac{2}{\sqrt{\alpha_n}}
  \int_0^t\sqrt{V_s}\,\dd W_s,
  \qquad
  f_n(y):=\frac{\lambda_{\alpha_n}
  (t,-\alpha_n y/2)}{\alpha_n}.
\]
Then $Y_n\to I_t$ almost surely,
$f_n(Y_n)$ is a version of $\E[V_t\given Y_n]$,
and by U-shape $f_n$ is nondecreasing on
$(0,\infty)$.

On a product extension, let
$(V_t',I_t',(Y_n')_{n\ge1})$ be an independent
copy of $(V_t,I_t,(Y_n)_{n\ge1})$.
For every $0\le\psi\in C_c(\R^2)$ supported
in $D$, monotonicity of $f_n$ gives
\[
\begin{aligned}
  0&\le\E[(f_n(Y_n')-f_n(Y_n))\psi(Y_n,Y_n')]
    =\E[(V_t'-V_t)\psi(Y_n,Y_n')]\\
   &\longrightarrow\E[(V_t'-V_t)\psi(I_t,I_t')]
    =\int_D(m_t(y)-m_t(x))\psi(x,y)
     \,\mu_t(\dd x)\,\mu_t(\dd y).
\end{aligned}
\]
For the two equalities, use independence and
condition on $(Y_n,Y_n')$ and $(I_t,I_t')$,
respectively. The integrable bound
$\|\psi\|_\infty(V_t+V_t')$ justifies dominated
convergence.
The signed measure on $D$ with density
$m_t(y)-m_t(x)$ relative to
$\mu_t\otimes\mu_t$ has total variation at
most $2\E V_t$. It is therefore regular.
Since its integral against every nonnegative
$\psi\in C_c(D)$ is nonnegative, it is a
positive measure. On the set
$\{(x,y)\in D:m_t(y)<m_t(x)\}$ its density
is strictly negative, so this set has
$(\mu_t\otimes\mu_t)$-measure zero. This proves~%
\ref{it:mono}.
\end{proof}

\begin{remark}\label{rem:single-scale}
U-shape at all scales $0<\alpha\le1$ does not
imply~\ref{it:mono} of
Theorem~\ref{thm:shape}.
Let $I_1$ take the values $3/2,2,3$ with
probabilities proportional to $\sqrt i\,e^{i/8}$
at $i$, and let the corresponding values of
$V_1$ be $2,1,2$. These pairs are realised by
choosing, independently of $W$, the path
$V_s:=1+A_1r+A_2r(1-r)$, where $r:=(2s-1)^+$
and $(A_1,A_2)$ is one of $(1,3),(0,12),(1,21)$
in the same order. Put $z:=k^2/(12\alpha)$
and $b:=(\alpha-1)/8$. Dividing the three
weights in \eqref{eq:bayes} by the middle
one gives $e^{b/2-z},1,e^{z-b}$, so
\[
 \frac{\lambda_\alpha(1,k)}{\alpha}
 =2-\frac{1}{1+e^{b/2-z}+e^{z-b}},
 \qquad \alpha>0,\quad k\in\R.
\]
The derivative with respect to $z$ has the
sign of $e^{z-b}-e^{b/2-z}$, hence of
$z-3b/4$. Thus the slice is U-shaped exactly
for $0<\alpha\le1$. For every $\alpha>1$
it decreases in $|k|$ near zero.

For any $\bar\alpha>0$, replacing $V$ by
$V/\bar\alpha$ replaces $\lambda_\alpha$ by
$\lambda_{\alpha/\bar\alpha}$ and divides
both $I_1$ and $V_1$ by $\bar\alpha$.
The slice is then U-shaped for every
$0<\alpha\le\bar\alpha$, yet
\ref{it:mono} still fails. Thus no bounded
set of scales suffices in~%
\ref{it:sequence}.

Three values of $I_1$ are necessary for such
an example. If $I_1$ takes only two values
$i<j$, both atoms have positive mass under
the tilted law $\pi$ in \eqref{eq:slice-der}.
By that formula,
$\partial_k\lambda_\alpha(1,k)$ then has the
same sign as $m_1(j)-m_1(i)$ for every
$k,\alpha>0$.
\end{remark}

\section{From the conditional mean to convex
order}\label{sec:order}

Assume $\E I_T<\infty$ and $I_t>0$ almost
surely for $t\in(0,T]$. By Tonelli's theorem,
$\E V_t<\infty$ for almost every $t\in(0,T]$,
so Section~\ref{sec:shape} applies at those times.

Apply Brunick and Shreve
\cite[Corollary~3.7]{BrunickShreve2013} to $X$
on $[0,T]$, extending the coefficients by zero
after $T$.
This gives a weak
solution $\bar X$ with $\bar X_t\eqlaw X_t$
for every $t\le T$, measurable drift
$\widehat b$ and variance $\widehat\lambda$.
We take the diffusion coefficient to be
$\sqrt{\widehat\lambda}$, as in the proof of
\cite[Theorem~3.6]{BrunickShreve2013}.
For almost every $t$,
$\widehat\lambda(t,X_t)=\E[V_t\given X_t]$
and $\widehat b(t,X_t)=-\widehat\lambda(t,X_t)/2$
almost surely.

Let $\lambda$ be any nonnegative measurable
version of the local variance, so that
$\lambda(t,X_t)=\widehat\lambda(t,X_t)$ almost
surely for almost every $t$. By equality of
the marginals and Fubini's theorem, replacing
$(\widehat b,\widehat\lambda)$ by
$(-\lambda/2,\lambda)$ changes the coefficients
along $\bar X$ only on a
$\dd t\otimes\Prob$-null set. Thus $\bar X$
solves the projected SDE
\[
\dd\bar X_t=-\tfrac12\lambda(t,\bar X_t)\dd t
 +\sqrt{\lambda(t,\bar X_t)}\dd\bar W_t,\qquad
\bar X_0=0.
\]
For any such solution matching the marginals
of $X$, put
$I_t^{\LV}:=\int_0^t\lambda(s,\bar X_s)\dd s$.
Then
\begin{equation}\label{eq:means}
\E I_T^{\LV}
=\int_0^T\E[\lambda(t,\bar X_t)]\dd t
=\int_0^T\E[\lambda(t,X_t)]\dd t
=\int_0^T\E[V_t]\dd t=\E I_T.
\end{equation}
For integrable nonnegative variables of equal
mean, convex order is equivalent to comparing
the expected call payoffs $(i-K)^+$ for every
$K\ge0$ \cite[Section~3.A]{SS}.

Our main result is the following theorem.
\begin{theorem}\label{thm:order}
In the model of Section~\ref{sec:shape}, assume
that $\E I_T<\infty$ and $I_t>0$ almost surely
for every $t\in(0,T]$. Let $\lambda$ be
a strictly positive, jointly continuous version
of the local variance on $(0,T]\times\R$.
Let $\bar X$ be any weak solution of the
projected SDE with local variance $\lambda$,
and suppose that $\bar X_t\eqlaw X_t$ for
every $t\in[0,T]$. If \eqref{eq:mono} holds
for almost every $t\in(0,T]$, then
$I_T^{\LV}\lecx I_T$.
\end{theorem}

\begin{proof}
Fix $0<\delta<T$ and $K\ge0$. Let $\Phi$
be the convolution of $(\,\cdot-K)^+$ with a
smooth, compactly supported, nonnegative
mollifier of unit mass. Then $\Phi$ is
nonnegative, nondecreasing and convex, with
bounded derivatives of all positive orders.
Following Lucic \cite[proof of Theorem~3.1
and Lemma~C.1]{LucicRevisited}, we first
compare payoffs for bounded approximations
of $\lambda$ that are smooth in $k$.
Since $\Phi$ is nonnegative, we can bound the
local model price from below by retaining only
paths that stay in a bounded log-spot interval.
We then let this interval expand to $\R$.

\emph{Step 1. Sensitivity to instantaneous
variance.} Let $\beta$ be bounded and continuous
on $[\delta,T]\times\R$, with $\inf\beta>0$.
Assume that $\beta$ is smooth in $k$ with bounded
continuous spatial derivatives of all positive
orders. Let $U_\beta(t,k,i)$
be the expected payoff under the local model
with variance $\beta$, starting at time $t$
from log spot $k$ and integrated variance $i$.
Put
\[
\mathcal D:=\tfrac12(\partial_{kk}-\partial_k)
+\partial_i,\qquad H_\beta:=\mathcal D U_\beta.
\]
By Lucic \cite[Lemma~C.1 and its proof,
Eq.~(83), pp.~20--21]{LucicRevisited},
applied on $[\delta,T]$,
$U_\beta\in C^{1,2,1}$ has bounded, jointly continuous
derivatives of all positive orders in $(k,i)$.
It satisfies $(U_\beta)_t=-\beta H_\beta$
with $U_\beta(T,k,i)=\Phi(i)$. Moreover,
\begin{equation}\label{eq:FK}
 H_\beta(t,k,i)=\E_{t,k}\!\left[
 e^{\int_t^T\frac12(\beta_{kk}-\beta_k)
 (s,\widehat X_s)\dd s}
 \Phi'\!\left(i+\int_t^T
 \beta(s,\widehat X_s)\dd s\right)\right],
\end{equation}
where $\widehat X$ has drift $\beta_k-\beta/2$
and instantaneous variance $\beta$. Neither
the weight nor the law of $\widehat X$ depends
on $i$. Since $\Phi'$ is bounded, nonnegative
and nondecreasing, so is $H_\beta$ as a
function of $i$.

\emph{Step 2. Duhamel identity.}
Apply It\^o's formula to $U_\beta(t,X_t,I_t)$
on $[\delta,T]$. The stochastic integral is a
square-integrable martingale because
$\E I_T<\infty$ and $(U_\beta)_k$ is bounded.
Since $\beta$ and $H_\beta$ are bounded, the
absolute value of the drift is bounded by
$C_\beta(1+V_t)$, which is integrable over
$[\delta,T]\times\Omega$. Also,
\[
 0\le U_\beta(\delta,X_\delta,I_\delta)
 \le\Phi(0)+\|\Phi'\|_\infty
 \big(I_\delta+(T-\delta)\|\beta\|_\infty\big).
\]
Taking expectations gives
\begin{equation}\label{eq:duhamel}
\E[\Phi(I_T)]
-\E[U_\beta(\delta,X_\delta,I_\delta)]
 =\int_\delta^T\E[(V_t-\beta(t,X_t))
 H_\beta(t,X_t,I_t)]\dd t.
\end{equation}

\emph{\hypertarget{step-covariance}{Step 3}.
Sign of the conditional covariance.}
Let $\mathcal T$ be the full-measure set of $t\in(0,T]$ for which
$\E V_t<\infty$, \eqref{eq:mono} holds and $\lambda(t,X_t)=\E[V_t\given X_t]$
almost surely. For $t\in\mathcal T\cap[\delta,T]$, \eqref{eq:condmean} gives
\begin{align*}
\E[(V_t-\lambda(t,X_t))
&H_\beta(t,X_t,I_t)\given X_t]\\
&=\Cov(m_t(I_t),H_\beta(t,X_t,I_t)
\given X_t)\ge0.
\end{align*}
For $k\ne0$, normalise $w_{1,k}\dd\mu_t$ in \eqref{eq:bayes} to obtain
$\pi_{t,k}:=\Law(I_t\given X_t=k)$. Then $m_t\in L^1(\pi_{t,k})$ and
$\pi_{t,k}^{\otimes2}\ll\mu_t^{\otimes2}$. Pairing independent draws from $\pi_{t,k}$ gives the sign
by \eqref{eq:mono} and monotonicity of $H_\beta(t,k,\cdot)$, since $\Prob(X_t=0)=0$.
The discrete form of this weighted Chebyshev inequality
\cite[Ch.~IX, (1.1) and (1.4), pp.~239--240]{MPF1993} appears in
\eqref{eq:spectral-sums} in the proof of
Lemma~\ref{lem:derivatives}\ref{it:cov}.

\emph{Step 4. Approximation from below.}
We first use the U-shape to obtain a uniform
positive lower bound for $\lambda$ on
$[\delta,T]\times\R$.
For $t\in\mathcal T$, Theorem~\ref{thm:shape}
at $\alpha=1$ gives a U-shaped version of the
local variance. On $k\ne0$, $\lambda(t,\cdot)$
and \eqref{eq:bayes} agree everywhere by
continuity, since $\Law(X_t)$ has a positive
density there. Continuity at zero extends the
U-shape to $\R$. As $\mathcal T$ is dense,
continuity in $t$ gives the same conclusion
for every $t\in(0,T]$. Thus, for every
$(t,k)\in[\delta,T]\times\R$, we have
$\lambda(t,k)\ge\lambda(t,0)\ge2\eta$, where
$\eta:=\frac12\min_{t\in[\delta,T]}
\lambda(t,0)>0$.

Let $\zeta_n$ be a smooth cutoff equal to one
on $[-n,n]$ and zero outside $[-n-1,n+1]$, with
$0\le\zeta_n\le1$. Since $\lambda$ is uniformly
continuous on compact subsets of
$[\delta,T]\times\R$, we can convolve it
in $k$ with a smooth mollifier
supported on $[-1/n,1/n]$ so that the absolute
error on the support of $\zeta_n$ is at most
$\varepsilon_n:=\min(\eta/2,1/n)$ uniformly in
$t\in[\delta,T]$. Subtract $\varepsilon_n$ from
the convolution to obtain $\widetilde\beta_n$,
and set
\[
\beta_n(t,k):=\zeta_n(k)\,\widetilde\beta_n(t,k)
 +(1-\zeta_n(k))\,\eta.
\]
On the support of $\zeta_n$,
$\lambda-2\varepsilon_n
\le\widetilde\beta_n\le\lambda$.
Hence $\eta\le\beta_n\le\lambda$ everywhere.
Each $\beta_n$ is bounded, since it equals
$\eta$ outside $[-n-1,n+1]$, and satisfies the
hypotheses of Step~1. The $\beta_n$ converge
locally uniformly to $\lambda$. The upper
bound for $\beta_n$ on $[\delta,T]\times\R$
may depend on $n$.

In \eqref{eq:duhamel} with $\beta=\beta_n$, write
$V_t-\beta_n=(V_t-\lambda)+(\lambda-\beta_n)$.
The first term contributes the conditional
covariance of Step~3 and the second contributes
$(\lambda-\beta_n)H_{\beta_n}\ge0$.
Since $I_\delta\ge0$ and $U_{\beta_n}$ is
nondecreasing in $i$, this yields
\[
\E[\Phi(I_T)]
\ge\E[U_{\beta_n}(\delta,X_\delta,0)].
\]

\emph{Step 5. Localisation in log spot.}
Let $X^n$ solve the local log-spot equation
with variance $\beta_n$ on $[\delta,T]$,
starting with law $\Law(X_\delta)$.
For a continuous variance function $a$ on
$[\delta,T]\times\R$ and
$\omega\in C([\delta,T],\R)$, put
\[
 F_a(\omega):=\Phi\!\left(
 \int_\delta^T a(t,\omega(t))\dd t\right).
\]
By the definition of $U_{\beta_n}$ and
uniqueness in law for the smooth approximations,
\[
 \E[U_{\beta_n}(\delta,X_\delta,0)]
 =\E[F_{\beta_n}(X^n)].
\]

Fix $R>1$ and set
\[
 \pi_R(k):=(-R)\vee(k\wedge R),\qquad
 a^R(t,k):=a(t,\pi_R(k)),\qquad
 \chi_R(\omega):=1\wedge(R-\|\omega\|_\infty)^+ .
\]
Let $X^{n,R}$ and $\bar X^R$ be local log spots
with variances $\beta_n^R$ and $\lambda^R$,
respectively, both starting at $\delta$ with
law $\Law(X_\delta)=\Law(\bar X_\delta)$.
For fixed $R$,
\[
 \eta\le\beta_n^R\le\lambda^R
 \le\max_{[\delta,T]\times[-R,R]}\lambda,
 \qquad
 \|\beta_n^R-\lambda^R\|_\infty\longrightarrow0.
\]
The drifts and variances are bounded and
continuous, and the variances are uniformly
elliptic. By Ethier and Kurtz
\cite[Chapter~8, Theorem~1.7]{EK},
the corresponding martingale problems are
well posed for every starting time
$t\in[\delta,T]$ and initial position
$k\in\R$. We use the equivalence
between solutions of these martingale problems
and weak solutions of the corresponding SDEs
\cite[Section~5.4]{KS}.

For $a=\beta_n$ or $\lambda$, the local equations
with variances $a$ and $a^R$ agree up to the
first exit from $(-R,R)$. Uniqueness in law
up to exit follows by continuing any stopped
solution from its exit time and position
using the solution law for $a^R$. The resulting
law solves the martingale problem for $a^R$
on $[\delta,T]$ and is therefore unique.
Since
$\chi_R$ vanishes on exit, including when the
initial point lies outside $(-R,R)$, we have
\begin{equation}\label{eq:stopped-payoffs}
\begin{aligned}
 \E[\chi_R(X^n)F_{\beta_n}(X^n)]
 &=\E[\chi_R(X^{n,R})F_{\beta_n^R}(X^{n,R})],\\
 \E[\chi_R(\bar X)F_\lambda(\bar X)]
 &=\E[\chi_R(\bar X^R)F_{\lambda^R}(\bar X^R)] .
\end{aligned}
\end{equation}
Here $\bar X$ denotes the given solution
restricted to $[\delta,T]$.

\emph{Step 6. Passage to the limit.}
For fixed $R$, boundedness of the clipped
coefficients and the Burkholder--Davis--Gundy
inequality give
\[
 \E|X_t^{n,R}-X_s^{n,R}|^4
 \le C_{\delta,R,T}|t-s|^2,\qquad
 \delta\le s\le t\le T,
\]
uniformly in $n$. Together with the common
initial law this gives tightness in
$C([\delta,T],\R)$. On each
$f\in C_c^\infty(\R)$ the generators
$\tfrac12\beta_n^R(f''-f')$ converge uniformly
to $\tfrac12\lambda^R(f''-f')$. Passing to
the limit in the martingale identities against
bounded continuous functions of the past shows
that every limit solves the martingale problem
for $\lambda^R$. Hence $X^{n,R}$ converges
in law to $\bar X^R$.

The functional $\chi_R F_{\lambda^R}$ is
bounded and continuous, and
\[
 \|F_{\beta_n^R}-F_{\lambda^R}\|_\infty
 \le (T-\delta)\|\Phi'\|_\infty
 \|\beta_n^R-\lambda^R\|_\infty\longrightarrow0 .
\]
By nonnegativity of $\Phi$ and
\eqref{eq:stopped-payoffs},
\[
\begin{aligned}
 \liminf_{n\to\infty}
 \E[U_{\beta_n}(\delta,X_\delta,0)]
 &\ge\lim_{n\to\infty}
 \E[\chi_R(X^{n,R})F_{\beta_n^R}(X^{n,R})]\\
 &=\E[\chi_R(\bar X^R)F_{\lambda^R}(\bar X^R)]
 =\E[\chi_R(\bar X)F_\lambda(\bar X)].
\end{aligned}
\]
Since $\chi_R\uparrow1$ on continuous paths,
monotone convergence as $R\uparrow\infty$ gives
\begin{equation}\label{eq:order-liminf}
 \liminf_{n\to\infty}\E[U_{\beta_n}(\delta,X_\delta,0)]
 \ge\E\!\left[\Phi\!\left(
 \int_\delta^T\lambda(t,\bar X_t)\dd t\right)\right].
\end{equation}
Combining this with Step~4 and letting
$\delta\downarrow0$ by monotone convergence
gives $\E[\Phi(I_T)]\ge\E[\Phi(I_T^{\LV})]$.
As the support of the mollifier shrinks to
zero, $\Phi$ converges uniformly to
$(\,\cdot-K)^+$. The call inequalities and
the equal means in \eqref{eq:means} complete
the proof.
\end{proof}

\Needspace{12\baselineskip}
\begin{proposition}\label{prop:strict}
Under the hypotheses of
Theorem~\ref{thm:order}, fix $K>0$ and put
$B_-:=(0,K/4)$ and $B_+:=(2K,\infty)$.
Suppose that for some $t_0\in(0,T)$ the
following hold.
\begin{enumerate}
\item\label{it:strict-regular}
For some $r>0$, $\partial_k\lambda$ exists on
$[t_0,T]\times[-r,r]$ and is Lipschitz in $k$
uniformly in $t$.
\item\label{it:strict-mass}
For almost every $t\in(t_0,T)$,
\[
 (\mu_t\otimes\mu_t)
 \{(u,v)\in B_-\times B_+:m_t(u)<m_t(v)\}>0.
\]
\end{enumerate}
Then for every weak solution as in
Theorem~\ref{thm:order},
\[
 \E[(I_T^{\LV}-K)^+]<\E[(I_T-K)^+].
\]
\end{proposition}

\begin{proof}
In the proof of Theorem~\ref{thm:order}, take
$0<\delta<t_0$ and convolve $(\,\cdot-K)^+$
with a smooth nonnegative mollifier supported
on $[-\varepsilon,\varepsilon]$, where
$0<\varepsilon<K/4$. Denote the resulting
payoff by $\Phi_\varepsilon$ and the functions
in Step~1 for $\beta_n$ by $U_{n,\varepsilon}$
and $H_{n,\varepsilon}$.

\emph{Lower bound for the sensitivity.}
Let $r$ and $L$ be the radius and Lipschitz
constant in~\ref{it:strict-regular}. By Step~4,
$\lambda(t,\cdot)$ is even, so
\[
 \partial_k\lambda(t,0)=0,\qquad
 |\partial_k\lambda(t,k)|\le L|k|\le Lr,
 \qquad (t,k)\in[t_0,T]\times[-r,r].
\]
Put $a:=\min(1,r/3)$. For all sufficiently
large $n$, we have $2a<n$ and $1/n\le a$.
For $|k|\le2a$ the cutoff in Step~4 is one
and the mollifier uses only values on
$[k-1/n,k+1/n]\subseteq[-3a,3a]\subseteq[-r,r]$.
Thus on $[t_0,T]\times[-2a,2a]$, $(\beta_n)_k$
is a spatial average of $\partial_k\lambda$,
so it is bounded by $Lr$ and $L$-Lipschitz
in $k$. Hence $|(\beta_n)_{kk}|\le L$, while
$0<\beta_n\le\lambda$ bounds $\beta_n$ itself.
All three bounds are uniform in $n,\delta$.

In \eqref{eq:FK} with $\beta=\beta_n$ let
$C\ge1$ bound the variance, the absolute drift
and $\tfrac12|(\beta_n)_{kk}-(\beta_n)_k|$
on $[t_0,T]\times[-2a,2a]$.
Choose $0<h<T-t_0$ with
$Ch\le\min(K/4,a^2/8)$. Fix $t\in[T-h,T]$
and $|k|\le a$. Let $\Prob_{t,k}$ be the law
of the auxiliary diffusion $\widehat X$
started at $k$ at time $t$, and put
\[
 \Omega_{t,k}:=\{\omega\in C([t,T],\R):
 \omega(t)=k\},\qquad
 E:=\{\omega\in\Omega_{t,k}:
 \sup_{t\le s\le T}|\omega(s)|\le2a\}.
\]
Then $\Prob_{t,k}(E)\ge1/2$. Indeed, up to
exit from $[-2a,2a]$ the drift
contributes at most $Ch\le a^2/8\le a/2$
in absolute value. Thus exit requires the
stopped martingale part to reach absolute
value $a/2$. Its quadratic variation is at
most $Ch$, so Doob's inequality applied to
its square gives $\Prob_{t,k}(E^c)\le
4Ch/a^2\le1/2$.

For $\omega\in\Omega_{t,k}$, put
$A(\omega):=\int_t^T\beta_n(s,\omega(s))\dd s$
and let $Z(\omega)$ be the exponential weight
in \eqref{eq:FK} with $\widehat X_s=\omega(s)$.
By Step~4, $\beta_n\ge\eta>0$ and, for fixed
$n$, $\beta_n$ and its first two spatial
derivatives are bounded. Thus, by the choice
of $C$,
\[
 \begin{aligned}
  0\le A(\omega)&<\infty,\quad
  &0<Z(\omega)&<\infty,
  &&\omega\in\Omega_{t,k},\\
  A(\omega)&\le Ch\le K/4,
  &Z(\omega)&\ge e^{-Ch},
  &&\omega\in E.
 \end{aligned}
\]
For $u\in B_-$ and $v\in B_+$, we have
$v+A(\omega)>2K>K+\varepsilon$ for all
$\omega\in\Omega_{t,k}$ and
$u+A(\omega)<K/2<K-\varepsilon$ for
$\omega\in E$. Since the mollifier is
supported on $[-\varepsilon,\varepsilon]$
and $0\le\Phi_\varepsilon'\le1$, we obtain
\[
 \Phi_\varepsilon'(v+A(\omega))
 -\Phi_\varepsilon'(u+A(\omega))
 =1-\Phi_\varepsilon'(u+A(\omega))\;
 \begin{cases}
  =1 & \text{if }\omega\in E,\\
  \ge0 & \text{if }\omega\in E^c.
 \end{cases}
\]
Hence \eqref{eq:FK} gives
\[
 H_{n,\varepsilon}(t,k,v)
 -H_{n,\varepsilon}(t,k,u)
 \ge \E_{t,k}[Z\one_E]
 \ge e^{-Ch}\Prob_{t,k}(E)
 \ge c_*:=e^{-Ch}/2.
\]

\emph{Lower bound for the covariance.}
Take $t\in\mathcal T\cap(T-h,T)$ as in Step~3
such that~\ref{it:strict-mass} holds, and
$k\ne0$. Put $w:=w_{1,k}(I_t)$,
$a_\pm:=\E[\one_{B_\pm}(I_t)w]$ and
$b_\pm:=\E[V_t\one_{B_\pm}(I_t)w]$.
With $\pi_{t,k}$ as in Step~3,
\[
 \Delta_*(t,k):=\int_{B_-}\!\int_{B_+}
 (m_t(v)-m_t(u))\,
 \pi_{t,k}(\dd v)\,\pi_{t,k}(\dd u)
 =\frac{a_-b_+-a_+b_-}{(\E w)^2}>0.
\]
Indeed, $\pi_{t,k}$ is equivalent to $\mu_t$,
so strict positivity follows from
\eqref{eq:mono} and~\ref{it:strict-mass}.
The quotient is measurable in $(t,k)$ and
independent of the version of $m_t$. Set
$\Delta_*=0$ at $k=0$ and on the exceptional
null set of times.

For $0<|k|\le a$, restrict the two independent
draws in Step~3 to $B_-\times B_+$ and
$B_+\times B_-$. Equal contributions cancel
the factor $1/2$ and the integrand is
nonnegative elsewhere. Thus the conditional
covariance is at least $c_*\Delta_*(t,k)$.
As in Step~4, \eqref{eq:duhamel} gives
\[
 \E[\Phi_\varepsilon(I_T)]
 -\E[U_{n,\varepsilon}(\delta,X_\delta,0)]
 \ge c_*\int_{T-h}^T
 \E[\one_{\{0<|X_t|\le a\}}\Delta_*(t,X_t)]
 \dd t>0.
\]
Here $\Prob(0<|X_t|\le a)>0$ for every $t>0$
by the conditional Gaussian law. The lower
bound is finite by
$\Delta_*(t,X_t)\le\lambda(t,X_t)$ almost
surely for almost every $t$ and
\eqref{eq:means}. It is independent of
$n,\delta,\varepsilon$. Applying
\eqref{eq:order-liminf} with $\Phi=\Phi_\varepsilon$
therefore gives
\[
 \E[\Phi_\varepsilon(I_T)]
 -\E\!\left[\Phi_\varepsilon\!\left(
 \int_\delta^T\lambda(t,\bar X_t)\dd t\right)\right]
 \ge c_*\int_{T-h}^T
 \E[\one_{\{0<|X_t|\le a\}}\Delta_*(t,X_t)]\dd t.
\]
Letting $\delta\downarrow0$ and then
$\varepsilon\downarrow0$ as in Step~6
preserves this strictly positive lower bound.
\end{proof}

\section{Uncorrelated Heston model}\label{sec:heston}

In the Heston model with
independent spot and variance drivers, let
\begin{equation}\label{eq:cir-sde}
\dd V_t=(a-\kappa V_t)\dd t+\xi\sqrt{V_t}\dd B_t,
\qquad V_0=v_0>0,\quad a:=\kappa\theta,
\quad B\perp W.
\end{equation}
We solve \eqref{eq:cir-sde} in the usual augmentation of the natural filtration of $B$.
For the spot equation in Section~\ref{sec:shape} we take $\cG$ to be the
completion of $\sigma(B_s:0\le s\le T)$.

Assume $\kappa,\theta,\xi>0$, and set
$c:=\xi^2/2$ and $d:=2a/c=4\kappa\theta/\xi^2$.
The Feller condition $2\kappa\theta\ge\xi^2$ is equivalent to $d\ge2$. To apply
Theorem~\ref{thm:order} we need \eqref{eq:mono} and a strictly positive,
jointly continuous version of $\lambda$.
\begin{theorem}\label{thm:cir}
For every $v_0>0$, $d>0$ and $t>0$, the integrated variance $I_t$ has a smooth, strictly
positive density $f_t$ on $(0,\infty)$. The conditional mean $m_t(i):=\E[V_t\given I_t=i]$
has a smooth version satisfying
\[
m_t'(i)>0\qquad\text{for every }i>0.
\]
\end{theorem}

The proof is given in Appendix~\ref{app:mono}.

\begin{remark}\label{rem:cir-ratios}
Appendix~\ref{app:mono} expresses $m_t(i)$ as an integral of the ratios $f_t(i-y)/f_t(i)$
over $y>0$ against a positive measure independent of $i$, with $f_t$ extended by zero.
Under the Feller condition, $f_t$ is log-concave, so each ratio is nondecreasing in $i$.
For $0<d<2$, log-concavity does not hold for all sufficiently small $v_0>0$ at fixed
$d,\kappa,\xi,t$ (see
\hyperlink{proof-log-concavity}%
{Appendix~\ref*{app:spectral}}).
For such $v_0$ the ratio fails to be nondecreasing for some $y>0$.
Indeed, if all the ratios were nondecreasing, comparing the ratio for $y$
at $i$ and $i+y$ would give $f_t(i)^2\ge f_t(i-y)f_t(i+y)$ for $0<y<i$.
Then $\log f_t$ would be midpoint concave and continuous, hence concave.
\end{remark}

Of the properties of $\lambda$ in the next
lemma, Theorem~\ref{thm:order} requires only
strict positivity and joint continuity.
The proof is given in
\hyperlink{proof-regular}%
{Appendix~\ref*{app:spectral}}.

\begin{lemma}\label{lem:regular}
For the CIR process $V$ in \eqref{eq:cir-sde}
with $v_0>0$ and $d>0$, the local variance
admits a jointly
continuous, strictly positive version $\lambda$ on $(0,T]\times\R$. For each $\delta\in(0,T)$,
it is locally Lipschitz in $k$, uniformly in $t\in[\delta,T]$, and satisfies
$\lambda(t,k)\le C_\delta(1+|k|)$ for some $C_\delta<\infty$ and all
$(t,k)\in[\delta,T]\times\R$.
\end{lemma}

\begin{corollary}\label{cor:heston}
For uncorrelated Heston with $v_0>0$ and $d>0$, and every $T>0$,
\[
 I_T^{\LV}\lecx I_T,\qquad
 \E[(I_T^{\LV}-K)^+]<\E[(I_T-K)^+]\quad\text{for every } K>0,
\]
where $I_T^{\LV}$ comes from any weak solution as in Theorem~\ref{thm:order}.
\end{corollary}

\begin{proof}
Theorem~\ref{thm:cir} gives \eqref{eq:mono} for every $t>0$, and Lemma~\ref{lem:regular}
gives a strictly positive, jointly continuous local variance. Since $\E I_T<\infty$ and $I_t>0$ almost surely for $t>0$,
Theorem~\ref{thm:order} gives the convex order.

For strictness, take $t_0=T/2$ in
Proposition~\ref{prop:strict}. Since
$\partial_{kk}w_{1,k}(i)=(k^2/i^2-1/i)w_{1,k}(i)$
and $\E[I_{T/2}^{-5/2}\sup_{s\le T}V_s]<\infty$,
the differentiation argument in the
\hyperlink{proof-regular}{proof} of
Lemma~\ref{lem:regular} gives
a bounded second spatial derivative of
$\lambda$ on $[T/2,T]\times[-r,r]$ for each
$r>0$. This proves~\ref{it:strict-regular}.
For each $K>0$ and $t>0$, Theorem~\ref{thm:cir}
gives positive $\mu_t$-mass to both $B_-$ and
$B_+$ and strict increase of $m_t$.
Thus~\ref{it:strict-mass} also holds.
\end{proof}

\begin{remark}\label{rem:heston-scales}
For uncorrelated Heston, Theorems~\ref{thm:shape}
and~\ref{thm:cir} give
$\partial_k\lambda_\alpha(t,k)>0$ for all
$k,t,\alpha>0$, since $m_t$ is strictly
increasing and $\mu_t$ has a density.
The scaled variance $\alpha V$ is CIR with
parameters $(\alpha v_0,\kappa,\alpha\theta,
\sqrt\alpha\,\xi)$ and the same Feller ratio.
\end{remark}

\section{The independent-coin counterexample}\label{sec:coin}

In the counterexample of Beiglb\"ock, Friz and
Sturm \cite[Example~2 and Section~3]{BeiglbockFrizSturm2011},
a fair coin independent of the Brownian motion
$W$ driving the asset price selects between
two variance paths on $[0,3]$. Paths A and B
take the successive values $(2,3,1)$ and
$(2,1,3)$ on the three unit intervals.
For $1<t<2$, both integrated and instantaneous
variance are higher on path A, so the
local volatility slice is U-shaped. For $2<t<3$,
\[
 i_A:=I_t^{\mathrm A}=5+(t-2),\quad
 i_B:=I_t^{\mathrm B}=3+3(t-2)<i_A,\quad
 V_t^{\mathrm A}=1<3=V_t^{\mathrm B}.
\]
Thus $m_t$ is strictly decreasing on
$\{i_B,i_A\}$ and \eqref{eq:mono} fails.
The paths are equally likely, so
\eqref{eq:bayes} gives, for $\alpha>0$ and
$k\in\R$,
\[
 \frac{\lambda_\alpha(t,k)}{\alpha}
 =1+\frac{2}{1+q\,e^{\gamma k^2}},\qquad
 q:=\sqrt{\frac{i_B}{i_A}}\,
 e^{-\alpha(i_A-i_B)/8},\qquad
 \gamma:=\frac{i_A-i_B}{2\alpha i_Ai_B}>0.
\]
Thus for $2<t<3$ and every $\alpha>0$ the
local volatility slice is inverted-U-shaped,
meaning that it is even and strictly decreasing in
$|k|$. The implied-volatility slice retains
the symmetric smile by the argument of
Renault and Touzi \cite{RT}.

In the original model ($\alpha=1$), both
paths give $I_3=6$, whereas Beiglb\"ock,
Friz and Sturm
\cite[Section~3]{BeiglbockFrizSturm2011}
show that $I_3^{\LV}$ is nonconstant.
In the \href{https://arxiv.org/abs/1001.4031}%
{preprint}, $t+1$ should read $t+2$ in the
two bounds for $x$ near zero following (3.3).
Since $\E I_3^{\LV}=6$ by
\eqref{eq:means}, the local model gives the
higher call price at strike $6$,
\[
  \E[(I_3^{\LV}-6)^+]>0=\E[(I_3-6)^+].
\]

\appendix
\section{Conditional monotonicity for the CIR process}\label{app:mono}
\setcounter{equation}{0}
\renewcommand{\theequation}{A.\arabic{equation}}
\renewcommand{\theHequation}{A.\arabic{equation}}
\DeclareRobustCommand{\appstep}[1]{%
  \hyperlink{app-step-#1}{Step~#1}}

We prove Theorem~\ref{thm:cir}. The main task
is to show that $m_T'(i)>0$ for all $T,i>0$.
Under the Feller condition, $f_T$ is
log-concave by Remark~\ref{rem:cir-ratios}.
In the notation of Step~0, applying
\eqref{eq:conv-slope} with $f=p$ and
$h=\gamma\mathcal K+xG$ gives strict
positivity of $m_T'$.
Below the Feller threshold,
log-concavity fails for small $v_0$.
We outline the argument for all $d>0$.

\emph{\hypertarget{app-step-0}{Step~0}.
Initial analysis
(equations \eqref{eq:transforms}--%
\eqref{eq:conditional-mean}).}
Fix $T,i>0$.
The
conditional mean $m_T(i):={\E[V_T\given I_T=i]}$
can be written as
\begin{equation}\label{eq:mean-decomposition}
 m_T(i)=aT\,U(s)+v_0\,R(s),\qquad
 s=\frac{i}{cT^2},\quad c=\frac{\xi^2}{2},
 \quad b=\frac{\kappa T}{2},
\end{equation}
so the first term comes from the constant term $a$
in the drift in \eqref{eq:cir-sde} and the
second from the initial variance $v_0$.
To prove $m_T'(i)>0$, it thus suffices to show
that both $U'$ and $R'$ are positive on
$(0,\infty)$.
We treat $a>0$ as an independent drift parameter and allow
$\kappa,v_0\ge0$ with $d$ fixed. Put $\gamma=d/2$ and $x=v_0/(cT)$.
Differentiation with respect to the Laplace variable $z$ gives
\begin{equation}\label{eq:area-bound}
 0<(\gamma+x)U(s)+xR(s)\le 2s,
 \qquad s>0,\quad b,x\ge0,
\end{equation}
with equality on the right precisely when $b=0$. In particular,
$U(s)=4s/d$ when $b=x=0$.

\emph{\hypertarget{app-step-1}{Step~1}.
Proving $R'>0$ (Lemmas~\ref{lem:conv-slope}
and~\ref{lem:tilt}).}
Even when the density of $I_T$ fails to be log-concave,
a suitably weighted integral of the density remains log-concave.
Integration by parts then gives $R'(s)>0$
for every $s>0$ (see \eqref{eq:R-product}).

\emph{\hypertarget{app-step-2}{Step~2}.
Proving $U'>0$ (Proposition~\ref{prop:slopes}).}
If $U'(s;b,x)\le0$ for some $s>0$ and
$b,x\ge0$, the proof of
Lemma~\ref{lem:maximiser} constructs a
constrained maximiser at which $U'=0$.
Using Lemma~\ref{lem:derivatives}\ref{it:bounds},
we derive \eqref{eq:contact-direction} by
considering paths starting at this maximiser.
A scaling identity and $R'>0$ then yield a
contradiction.

\subsection*{\appstep{0}. Initial analysis}
\addcontentsline{toc}{subsection}%
  {Step 0. Initial analysis}
Consider \eqref{eq:cir-sde}, and fix $T>0$.
Recall that $c=\xi^2/2$ and $d=2a/c$. Put
$\gamma:=d/2$, $b:=\kappa T/2$,
$x:=v_0/(cT)$ and $s:=i/(cT^2)$.
Throughout Appendices~\ref{app:mono}
and~\ref{app:spectral}, we take $d>0$ and
$b,x\ge0$. Derivatives with respect to
$\theta\in\{b,x\}$ are taken from the right
at $\theta=0$.

Write $\sinhc(w):=\sinh(w)/w$ for $w\ne0$
and $\sinhc(0):=1$. For $z\in\mathbb C$,
$b\ge0$ and $0\le t\le1$ put
\[
 D_t:=\cosh(t\sqrt z)+bt\,\sinhc(t\sqrt z),
 \quad \Psi_t:=\dot D_t/D_t,\quad
 L_t:=\partial_b\log D_t,
\]
where the dot denotes the time derivative.
The even power series define $D_t$ as an
entire function of $z$. The quotients are
understood wherever $D_t\ne0$.
Since $\ddot D_t=zD_t$, the function $\Psi_t$
satisfies the Riccati equation
$\dot\Psi_t=z-\Psi_t^2$, $\Psi_0=b$.
Both $\partial_b\Psi_t$ and $\dot\Psi_t$ solve
$\dot y=-2\Psi_t y$,
with initial values $1$ and $z-b^2$. Hence
$\dot L_t=\partial_b\Psi_t=D_t^{-2}$ and
$\Psi_t=b+(z-b^2)L_t$.
At $t=1$ suppress the time subscript and set
\begin{equation}\label{eq:transforms}
 D=\cosh\sqrt z+b\,\sinhc(\sqrt z),\quad
 L=\frac{\sinhc(\sqrt z)}{D},\quad
 \Psi=b+(z-b^2)L,\quad P:=D^{-\gamma}e^{-x\Psi}.
\end{equation}
For $P$ we take the branch of $\log D$
real on the positive axis, initially on
$\Re z> -r_1$ by Lemma~\ref{lem:roots},
where $r_1$ is defined in
Appendix~\ref{app:spectral}. We have
\begin{equation}\label{eq:ident}
\begin{gathered}
 \partial_b\log D=L,\quad \partial_b L=-L^2,\quad
 \partial_b\Psi=D^{-2}=1-2bL-(z-b^2)L^2,\\
 2z\,\partial_z\log D=\Psi-bL,\qquad
 2z\,\partial_z\Psi=\Psi+(z-b^2-b)D^{-2},
\end{gathered}
\end{equation}
where the last two identities follow by differentiating
$D_t=D(t^2z,tb)$ and $\Psi_t=t^{-1}\Psi(t^2z,tb)$ at $t=1$ and
using $\dot\Psi_1=(z-b^2)D^{-2}$.
\Needspace{6\baselineskip}
Define $p$, $\mathcal K$ and $G$ on $(0,\infty)$
via their Laplace transforms
\begin{equation}\label{eq:kernel-transforms}
 \widehat p(z)=P(z),\qquad
 \widehat{\mathcal K}(z)=L(z),\qquad
 \widehat G(z)=D(z)^{-2},\qquad z\ge0,
\end{equation}
whose existence is proved in
Appendix~\ref{app:spectral}.
Extend functions by zero to the left.
With $\star$ denoting
convolution and primes denoting derivatives
with respect to
$s$, set
\begin{equation}\label{eq:ratios}
 U:=\frac{\mathcal K\star p}p,\qquad
 R:=\frac{G\star p}p.
\end{equation}
By Lemma~\ref{lem:spectral}\ref{it:smooth},
both ratios are well defined and smooth on
$(0,\infty)$.

\emph{A bound on $U$ and $R$.}
Put $q:=[\gamma(1+b)+xb]\mathcal K+x(1+b)G$ and
$\overline q(t):=\int_t^\infty q(v)\dd v$.
Since $L(0)=(1+b)^{-1}$ and $D(0)=1+b$, we have $\widehat q(0)=\gamma+x$.
By \eqref{eq:transforms} and \eqref{eq:ident}, for $z>0$,
\[
 -2\frac{\partial_zP}{P}
 =(\gamma+x)L+xD^{-2}
   +b\,\frac{\widehat q(0)-\widehat q(z)}{z}
 =(\gamma+x)L+xD^{-2}+b\,\widehat{\overline q}(z).
\]
Multiplying by $P$, inverting and dividing by $p(s)>0$ gives, for every $s>0$,
\[
 2s=(\gamma+x)U(s)+xR(s)
 +b\,\frac{(\overline q\star p)(s)}{p(s)} .
\]
The kernels $\mathcal K$ and $G$ are strictly positive on $(0,\infty)$
by \eqref{eq:kernel-series} and Lemma~\ref{lem:spectral}\ref{it:w}.
This proves \eqref{eq:area-bound} and its equality case.
In particular, $U$ extends continuously to $s=0$ with $U(0;b,x)=0$.

We now derive the formula for the conditional
mean in \eqref{eq:mean-decomposition}.
For $0\le t\le1$ put $Z_t:=V_{Tt}/(cT)$ and
$J_t:=\int_0^t Z_u\dd u=I_{Tt}/(cT^2)$.
With $\widehat B_t:=B_{Tt}/\sqrt T$,
\[
 \dd Z_t=(\gamma-2bZ_t)\dd t
 +\sqrt{2Z_t}\dd\widehat B_t,\qquad Z_0=x.
\]
Applying the joint Laplace transform and
change of law of Pitman and Yor
\cite[(2.k) and (6.3)]{PY} to $2Z$ with
$\beta=-b$ gives
\begin{equation}\label{eq:joint}
\E[e^{-zJ_1-\vartheta Z_1}]
=e^{b(\gamma+x)}P(z+b^2;b+\vartheta,x),
\quad z,\vartheta\ge0.
\end{equation}
Setting $\vartheta=0$ in \eqref{eq:joint}
and using \eqref{eq:kernel-transforms}, we
obtain by uniqueness of Laplace transforms
the density of $J_1=I_T/(cT^2)$,
\begin{equation}\label{eq:j-density}
 f_{J_1}(s)=cT^2f_T(cT^2s)
 =e^{b(\gamma+x)-b^2s}p(s;b,x),\qquad s>0.
\end{equation}

Since $\E Z_1<\infty$, differentiating
\eqref{eq:joint} with respect to $\vartheta$
at zero and using \eqref{eq:ident} gives
\[
 \E[Z_1e^{-zJ_1}]
 =e^{b(\gamma+x)}
 \big[(\gamma L+xD^{-2})P\big](z+b^2).
\]
By \eqref{eq:kernel-transforms}--%
\eqref{eq:ratios}, \eqref{eq:j-density},
the convolution theorem and uniqueness of
Laplace transforms, we obtain the version
\begin{equation}\label{eq:conditional-mean}
 \E[Z_1\given J_1=s]=\gamma U(s)+xR(s),
 \qquad s>0,
\end{equation}
which yields \eqref{eq:mean-decomposition} after rescaling.
In particular, \eqref{eq:area-bound} gives $m_T(i)\le 2i/T$.
Equality holds only when $b=x=0$, since $U>0$ and the upper bound
in \eqref{eq:area-bound} is strict for $b>0$.

\subsection*{\appstep{1}. Proving $R'>0$}
\addcontentsline{toc}{subsection}%
  {Step 1. Proving R' > 0}
By \eqref{eq:j-density}, the exponential tilt
of the law of $J_1$ with parameter $b^2$ has
density
\[
 \frac{e^{b^2s}f_{J_1}(s)}{\E[e^{b^2J_1}]}
 =\frac{p(s)}{P(0)},\qquad s>0,
\]
where $P(0)=\int_0^\infty p(s)\dd s<\infty$
by \eqref{eq:kernel-transforms}. By
Lemma~\ref{lem:spectral}\ref{it:smooth}, this
is the density of the infinite sum $S$ in
\eqref{eq:sum}. This representation
is inspired by the gamma series of
Pitman and Yor~\cite[Eqs.~(77)--(79)]{PY2003},
which we recover for
$b=x=0$; see also the related gamma expansion of
Glasserman and
Kim~\cite[Theorem~2.2]{GlassermanKim2011}.

Let $r=r_1$ be the smallest of the gamma
rates $r_n$ defined in
Appendix~\ref{app:spectral}. Set
\begin{equation}\label{eq:weighted-p}
 \widetilde p_\tau(s)
 :=\int_0^s e^{\tau t}p(t)\dd t,
 \qquad s\ge0,\quad \tau\ge0.
\end{equation}
To see why we take $\tau=r$, put
$w_\tau(t):=e^{\tau t}G(t)$ and recall \eqref{eq:ratios}. Cancelling the
exponential factors and integrating by parts
using $w_\tau(0)=\widetilde p_\tau(0)=0$, we
obtain
\begin{equation}\label{eq:R-product}
 R=\frac{G\star p}{p}
  =\frac{w_\tau\star \widetilde p_\tau'}
        {\widetilde p_\tau'}
  =\frac{\widetilde p_\tau}{\widetilde p_\tau'}
   \cdot\frac{w_\tau'\star \widetilde p_\tau}
             {\widetilde p_\tau},
 \qquad s>0,\quad\tau\ge0.
\end{equation}
Thus, to prove $R'>0$ even when $p$ is not
log-concave, it suffices to show that
$\widetilde p_\tau$ is log-concave and
$w_\tau'>0$ on $(0,\infty)$,
as the next lemma shows.

\begin{lemma}
\label{lem:conv-slope}
Let $0<\ell\le\infty$ and let $f\in C^1[0,\ell)$
be positive and log-concave on $(0,\ell)$ with
$f(0)=0$. Then for every
$h\in L^1_{\rm loc}([0,\ell))$ positive almost
everywhere,
\begin{equation}\label{eq:conv-slope}
 \Big(\frac{h\star f}{f}\Big)'(s)
 =\int_0^s h(t)\,\partial_s\!\left(
 \frac{f(s-t)}{f(s)}\right)\dd t>0,
 \qquad 0<s<\ell.
\end{equation}
\end{lemma}
\begin{proof}
Fix $0<s<a<\ell$. Since $f(0)=0$, the zero
extension of $f$ is Lipschitz on $[-a,a]$
with constant $M:=\max_{[0,a]}|f'|$. Write
$(h\star f)(u)=\int_0^a h(t)f(u-t)\dd t$
for $0<u<a$. At $u=s$ the difference quotients
of the integrand converge for almost every $t$
and are bounded by $M|h(t)|$. Thus dominated
convergence gives
$(h\star f)'(s)=\int_0^s h(t)f'(s-t)\dd t$
with no boundary term. The quotient rule gives
the equality in \eqref{eq:conv-slope}.

By log-concavity, $(\log f)'$ is nonincreasing.
Hence for $0<t<s<\ell$,
\[
 \partial_s\!\left(\frac{f(s-t)}{f(s)}\right)
 =\frac{f(s-t)}{f(s)}
 \big[(\log f)'(s-t)-(\log f)'(s)\big]\ge0.
\]
Since $f(0)=0$, log-concavity implies
$(\log f)'(0+)=+\infty$. Thus, for each
$s\in(0,\ell)$, the inequality is strict for
all $t\in(s-\delta,s)$ for some $\delta\in(0,s)$.
Since $h>0$ almost everywhere, the integral
in \eqref{eq:conv-slope} is strictly positive.
\end{proof}

The next lemma shows that $\widetilde p_\tau$
is log-concave for $0\le\tau\le r$ and that
$w_\tau'>0$ on $(0,\infty)$ for $\tau\ge r$.
The two ranges stated for arbitrary $d>0$
intersect only at the smallest gamma rate
$\tau=r$.
\hypertarget{proof-R}{For this choice}, the
first factor in \eqref{eq:R-product} is
nondecreasing by log-concavity and the second
has positive derivative by
Lemma~\ref{lem:conv-slope}. Thus $R'(s)>0$
for all $s>0$ and $b,x\ge0$. For $d\ge2$,
$\widetilde p_\tau$ is in fact log-concave
for every $\tau\ge0$ (see the
\hyperlink{proof-log-concavity}{proof} of
Remark~\ref{rem:cir-ratios} in
Appendix~\ref{app:spectral}).

\Needspace{7\baselineskip}
\begin{lemma}\label{lem:tilt}
Let $r$ be the smallest gamma rate
in \eqref{eq:sum}. The following holds for all
$d>0$ and $b,x\ge0$.
\begin{enumerate}
\setlength{\itemsep}{-\parsep}
\item\label{it:tilt}
For $0\le\tau\le r$, the function
$\widetilde p_\tau$ in \eqref{eq:weighted-p}
is positive and log-concave on $(0,\infty)$.
\item\label{it:w-tilt}
$w_\tau'(t)>0$ for every $t>0$ and $\tau\ge r$.
\end{enumerate}
\end{lemma}
\begin{proof}
\ref{it:tilt} Write $S_n$ for the $n$th summand in \eqref{eq:sum}. For
$0\le\tau<r$ put $\rho_n:=r_n-\tau$. Since $r_n$ grows quadratically and
$\nu_n=O(r_n)$, independence and monotone convergence give
\[
 \log\E e^{\tau S}=\sum_{n\ge1}\left(
 \gamma\log\frac{r_n}{\rho_n}+\frac{x\nu_n\tau}{r_n\rho_n}\right)<\infty.
\]
Define the probability measure $\Prob_\tau$ by
$\dd\Prob_\tau/\dd\Prob=e^{\tau S}/\E[e^{\tau S}]$
and write $\E_\tau$ for expectation under
$\Prob_\tau$. For $m\ge1$ and
$z_1,\ldots,z_m\ge0$, independence under
$\Prob$ gives
\[
 \E_\tau\!\left[e^{-\sum_{n=1}^m z_nS_n}\right]
 =\prod_{n=1}^m
 \frac{\E[e^{(\tau-z_n)S_n}]}{\E[e^{\tau S_n}]}
 =\prod_{n=1}^m\left[
 \left(\frac{\rho_n}{\rho_n+z_n}\right)^\gamma
 \exp\!\left(-\frac{x\nu_n}{\rho_n}
 \frac{z_n}{\rho_n+z_n}\right)\right].
\]
By uniqueness of Laplace transforms, the $S_n$
remain independent under $\Prob_\tau$.
The $n$th factor in the last product is the
Laplace transform of the corresponding summand in
\eqref{eq:sum}
with gamma and exponential rates $\rho_n$ and
Poisson mean $x\nu_n/\rho_n$.
Hence $2\rho_n S_n$ has a noncentral $\chi^2_d$
law with noncentrality $2x\nu_n/\rho_n$.
It follows that each $S_n$ has a
log-concave distribution function by Finner
and Roters~\cite[Theorem~3.4]{FR}.
By Bad\'ia, Sang\"uesa and Federgruen
\cite[Lemma~1(b)]{Badia}, this property is
preserved under convolution, so the partial
sums have log-concave distribution functions.
As the partial sums increase to $S$, these
functions decrease pointwise to
$\Prob_\tau(S\le s)=\widetilde p_\tau(s)/
(P(0)\E[e^{\tau S}])$.
Thus $\widetilde p_\tau$ is log-concave.
As $\tau\uparrow r$,
$\widetilde p_\tau(s)\uparrow
\widetilde p_r(s)<\infty$
for each $s>0$, so $\widetilde p_r$ is also
log-concave.

Since $p>0$ on $(0,\infty)$ by
Lemma~\ref{lem:spectral}\ref{it:smooth},
so is $\widetilde p_\tau$.

\ref{it:w-tilt} By
Lemma~\ref{lem:spectral}\ref{it:w},
$w_r(t)>0$ and $w_r'(t)>0$ for $t>0$.
Hence, from $w_\tau(t)=e^{(\tau-r)t}w_r(t)$,
we obtain
\[
 w_\tau'(t)=e^{(\tau-r)t}
 \big[w_r'(t)+(\tau-r)w_r(t)\big]>0,
 \qquad \tau\ge r,\quad t>0.\qedhere
\]
\end{proof}

\Needspace{7\baselineskip}
\subsection*{\appstep{2}. Proving $U'>0$}
\addcontentsline{toc}{subsection}%
  {Step 2. Proving U' > 0}
By \eqref{eq:j-density} and
Lemma~\ref{lem:spectral}\ref{it:smooth},
$I_T$ has a smooth, strictly positive density
on $(0,\infty)$. Since $U$ and $R$ are smooth,
\eqref{eq:mean-decomposition} and \appstep{1}
reduce the remaining assertion of
Theorem~\ref{thm:cir} to the following
proposition.

\begin{proposition}
\label{prop:slopes}
Let $d>0$ and $b,x\ge0$. Then
$U'(s;b,x)>0$ for every $s>0$.
\end{proposition}

We first examine how far the argument of
\appstep{1} extends to $U$.
Fix $d>0$.
By \eqref{eq:ratios}, \eqref{eq:weighted-p}
and \eqref{eq:kernel-series},
\[
 U(s)=\sum_{n\ge1}k_n
 \frac{e^{-r_ns}\widetilde p_{r_n}(s)}{p(s)}
 =\sum_{n\ge1}k_n
 \frac{\widetilde p_{r_n}(s)}
      {\widetilde p_{r_n}'(s)},
 \qquad s>0,\quad b,x\ge0,
\]
where $k_n=2r_n/(r_n+b+b^2)$
(see Appendix~\ref{app:spectral}).
Since $0<r=r_1<r_2<\cdots$,
the hypothesis $0\le\tau\le r$ in
Lemma~\ref{lem:tilt}\ref{it:tilt} holds for
$\tau=r_n$ only when $n=1$.
Thus the argument of Step~1 does not cover
the full sum for arbitrary $d>0$.

We argue by contradiction. Put $H:=U'$,
$\delta:=\gamma/(\gamma+1)$ and
$y:=(b+\delta)\sqrt s$. Suppose that
$H(s;b,x)\le0$ for some $s>0$ and $b,x\ge0$.
In the proof of
Lemma~\ref{lem:maximiser}, we maximise
$e^{-Cb}U$ subject to $H\le0$ and
$y\le Y$ for suitable $Y$ and $C$. The resulting
maximiser $(s^*,b^*,x^*)$ satisfies
\eqref{eq:contact}, so we can apply
Lemma~\ref{lem:derivatives}. For the chosen
weight, the bounds on $U_x$ and $U_b$ in
part~\ref{it:bounds} show that decreasing
$x$ or $b$ slightly, when
positive, increases the objective if $y$ and
the other parameter are held fixed. By
maximality, $H$ must then be positive, which
yields \eqref{eq:contact-direction}.

For $b>0$, holding
$x$ and $y$ fixed gives
$(b+\delta)\dd s/\dd b=-2s$, so
\[
 (b+\delta)\left.\frac{\dd H}{\dd b}\right|_{x,y}
 =(b+\delta)H_b-2sH_s.
\]
We shall first exclude $x^*>0$ using
\eqref{eq:contact-direction}
and Lemma~\ref{lem:derivatives}\ref{it:var}--%
\ref{it:cov}. Then
\eqref{eq:area-bound} rules out $b^*=0$.
At $x^*=0<b^*$, the displayed expression
is nonpositive by
\eqref{eq:contact-direction}
and strictly positive by
\eqref{eq:zero-contradiction}, a contradiction.

\Needspace{11\baselineskip}
\begin{lemma}
\label{lem:maximiser}
Put $H(s;b,x):=\partial_s U(s;b,x)$ and
$\delta:=\gamma/(\gamma+1)$.
Let $(\bar s,\bar b,\bar x)
\in(0,\infty)\times[0,\infty)^2$ be such that
$H(\bar s;\bar b,\bar x)\le0$.
Then there exists $(s^*,b^*,x^*)
\in(0,\infty)\times[0,\infty)^2$ such that
\begin{equation}\label{eq:contact}
 H_s(s^*;b^*,x^*)\le0,\quad
 H(s^*;b^*,x^*)=0,\quad
 U(s;b^*,x^*)\le U(s^*;b^*,x^*)
 \quad\text{for }0<s<s^*.
\end{equation}
\end{lemma}
\begin{proof}
Choose $Y\ge(\bar b+\delta)\sqrt{\bar s}$,
$C>2(Y/\delta)^2$, and put
\[
 \mathcal E:=\{(s,b,x):s>0,\ b,x\ge0,\,
 (b+\delta)\sqrt s\le Y,\ H(s;b,x)\le0\},\quad
 \mathcal J(s;b,x):=e^{-Cb}U(s;b,x).
\]
By~\eqref{eq:ratios}, $U,R>0$,
so~\eqref{eq:area-bound} gives
\begin{equation}\label{eq:objective-bound}
 0<\mathcal J(s;b,x)=e^{-Cb}U(s;b,x)
 \le\frac{2s\,e^{-Cb}}{\gamma+x},
 \qquad (s,b,x)\in\mathcal E.
\end{equation}
Put
\[
 M:=\mathcal J(\bar s;\bar b,\bar x)
 =e^{-C\bar b}U(\bar s;\bar b,\bar x)>0,\qquad
 \overline{\mathcal E}:=\{(s,b,x)\in\mathcal E:
 \mathcal J(s;b,x)\ge M\}.
\]
Then $(\bar s,\bar b,\bar x)
\in\overline{\mathcal E}$, and
the constraint $(b+\delta)\sqrt s\le Y$ and
the bound~\eqref{eq:objective-bound} give
\[
 \frac{M\gamma}{2}\le s\le(Y/\delta)^2
 <\frac C2,\qquad
 (\gamma+x)e^{Cb}\le\frac{2s}{M}<\frac CM,
 \qquad (s,b,x)\in\overline{\mathcal E}.
\]
These bounds and the continuity of $H$ and
$\mathcal J$ imply that
$\overline{\mathcal E}$ is compact.
Since $\mathcal J<M$ on
$\mathcal E\setminus\overline{\mathcal E}$,
\[
 \sup_{\mathcal E}\mathcal J
 =\max_{\overline{\mathcal E}}\mathcal J\ge M.
\]

Let $(s^*,b^*,x^*)$ be any such maximiser.
By continuity, $U(\cdot;b^*,x^*)$ attains
its maximum on $[0,s^*]$ at some $s_{\max}$.
If $U(s_{\max})>U(s^*)$, then
$0<s_{\max}<s^*$ since $U(0)=0<U(s^*)$.
Hence $H(s_{\max})=U'(s_{\max})=0$ and
$(b^*+\delta)\sqrt{s_{\max}}
<(b^*+\delta)\sqrt{s^*}\le Y$,
so $(s_{\max},b^*,x^*)\in\mathcal E$. But then
\[
 \mathcal J(s_{\max};b^*,x^*)
 =e^{-Cb^*}U(s_{\max})
 >e^{-Cb^*}U(s^*)=\mathcal J(s^*;b^*,x^*),
\]
contradicting maximality. Thus $U(s)\le U(s^*)$
for $0<s<s^*$. Taking the derivative from the
left gives $H(s^*)\ge0$,
while $(s^*,b^*,x^*)\in\mathcal E$ gives
$H(s^*)\le0$. Thus $U'(s^*)=H(s^*)=0$.
By Taylor's theorem and $U'(s^*)=0$,
we have
\[
 H_s(s^*)=U''(s^*)=\lim_{s\uparrow s^*}
 \frac{2\big(U(s)-U(s^*)\big)}{(s^*-s)^2}\le0,
\]
proving \eqref{eq:contact}.
\end{proof}

\Needspace{12\baselineskip}
\begin{lemma}
\label{lem:derivatives}
Let $(s^*,b^*,x^*)
\in(0,\infty)\times[0,\infty)^2$ satisfy
\eqref{eq:contact}. Put $u^*:=U(s^*;b^*,x^*)$,
$h:=(u^*-U)p$ and $F:=\mathcal K\star h$.
We suppress the arguments $(b^*,x^*)$. Set
\begin{equation}\label{eq:derivative-defs}
 \psi:=-\frac{p'(s^*)}{p(s^*)},\quad
 Q:=\frac{\mathcal K\star \mathcal K\star p}{p},
 \quad A:=\Big(\frac{F}{p}\Big)'(s^*),\quad
 A_G:=\Big(\frac{G\star h}{p}\Big)'(s^*).
\end{equation}
\begin{enumerate}
\setlength{\itemsep}{0pt}
\item\label{it:var}
$\partial_bU'(s^*)=(\gamma+1)A+x^*A_G$
and $A=-Q'(s^*)$.\\
If $A>0$, then $\psi>r$ and $A_G>0$.
\item\label{it:cov}
\refstepcounter{equation}\label{eq:ell}
$\displaystyle
 \partial_xU'(s^*)+\ell A
 =\frac{F(s^*)}{p(s^*)}(\log F)''(s^*)>0,\qquad
 \ell:=(b^*)^2-\frac{F'(s^*)}{F(s^*)}>1.$
\hfill\textup{(\theequation)}
\item\label{it:bounds}
$U_x(s^*;b^*,x^*)<0$ and
$U_b(s^*;b^*,x^*)\le 2s^*u^*$.
\end{enumerate}
\end{lemma}
\begin{proof}
Replacing $p$ by $h$ in \eqref{eq:weighted-p},
set
\[
 \widetilde h_\tau(s)
 :=\int_0^s e^{\tau t}h(t)\dd t
 =\int_0^s e^{\tau t}(u^*-U(t))p(t)\dd t,
 \qquad s,\tau\ge0.
\]
Since $u^*=U(s^*)$ and $U'(s^*)=0$ by
hypothesis, we have
\[
 h(s^*)=0,\qquad
 h'(s^*)=(u^*-U(s^*))p'(s^*)-U'(s^*)p(s^*)=0.
\]
By Lemma~\ref{lem:spectral}\ref{it:smooth},
$h$ is smooth, so we have
\[
 \widetilde h_\tau'(s^*)=e^{\tau s^*}h(s^*)=0,
 \qquad
 \widetilde h_\tau''(s^*)=e^{\tau s^*}
 \big(h'(s^*)+\tau h(s^*)\big)=0,\qquad \tau\ge0.
\]
Moreover, $U(s)\le u^*$ on $[0,s^*]$ gives
$h\ge0$ there. Since $U(0)=0<u^*$ and $p>0$ on
$(0,\infty)$, continuity of $U$ gives $h>0$
on $(0,\eta)$ for some $\eta\in(0,s^*)$, hence
$\widetilde h_\tau(s^*)>0$ for every
$\tau\ge0$. On each $[0,s]$, $h$ is bounded
and $\mathcal K$ is integrable, so, by
\eqref{eq:kernel-series} and dominated
convergence,
\[
 F(s)=(\mathcal K\star h)(s)=\sum_{n\ge1}F_n(s),
 \qquad F_n(s):=k_ne^{-r_ns}\widetilde h_{r_n}(s),
 \qquad s>0.
\]
Taking $\tau=r_n$ gives $F_n(s^*)>0$ and,
by the product rule,
\[
 F_n'(s^*)=-r_nF_n(s^*),\qquad
 F_n''(s^*)=r_n^2F_n(s^*),\qquad n\ge1.
\]
The functions $F$, $Q$ and $G\star h$
are smooth on
$(0,\infty)$ since $\mathcal K$ is locally
integrable on $[0,\infty)$ and $p$,
$\mathcal K\star p$ and $G$ have smooth zero
extensions by
Lemma~\ref{lem:spectral}\ref{it:smooth}.

The smooth zero extension of
$h=u^*p-\mathcal K\star p$
gives $h(0)=h'(0)=0$.
For $0\le s\le s^*+1$ and $j=0,1,2$,
\[
 |F_n^{(j)}(s)|
 =k_n\left|\int_0^s e^{-r_nt}
 h^{(j)}(s-t)\dd t\right|
 \le\frac{k_n}{r_n}
 \max_{0\le v\le s^*+1}|h^{(j)}(v)|.
\]
Since $k_n\le2$ and $\sum_n1/r_n<\infty$,
we can differentiate the series for $F$
twice term by term on $[0,s^*+1]$. Thus
$F^{(j)}(s^*)=\sum_{n\ge1}(-r_n)^j F_n(s^*)$
for $j=0,1,2$.

The probabilities
\mbox{$\pi_n:=F_n(s^*)/F(s^*)$}
therefore satisfy
\[
 \bar r:=\sum_n\pi_n r_n
 =-\frac{F'(s^*)}{F(s^*)},\qquad
 \sum_n\pi_n r_n^2=\frac{F''(s^*)}{F(s^*)}.
\]
Each $\pi_n$ is positive, so $\bar r>r_1=r$.

Fix $u^*=U(s^*;b^*,x^*)$.
For $s>0$ and $b,x\ge0$, define
\[
 h(s;b,x):=(u^*-U(s;b,x))p(s;b,x),\qquad
 F(s;b,x):=\big(\mathcal K(\cdot;b)\star
 h(\cdot;b,x)\big)(s).
\]
Since $\widehat h=(u^*-L)P$, the estimates in
the proof of
Lemma~\ref{lem:spectral}\ref{it:smooth}
justify differentiating the Fourier inversion
formula for $h$ with respect to $b$ and $x$.
Using \eqref{eq:transforms}, \eqref{eq:ident}
and $L^2P=u^*LP-L\widehat h$, we obtain
\[
 \partial_xh=-bh-F'+b^2F,\qquad
 \partial_bh=u^*\,pU-(\gamma+1)F-x\,G\star h .
\]
Since $h/p=u^*-U$, we obtain
\[
 \partial_\theta U
 =-\partial_\theta\!\left(\frac hp\right)
 =-\frac{\partial_\theta h}{p}
 +\frac{h\,\partial_\theta p}{p^2},
 \qquad \theta\in\{b,x\}.
\]
Now set $(b,x)=(b^*,x^*)$.
The last term and its $s$-derivative vanish at
$s^*$ since $h(s^*)=h'(s^*)=0$. Hence
$\partial_\theta U'(s^*)
=-\big((\partial_\theta h)/p\big)'(s^*)$.

\ref{it:var} With the notation of
\eqref{eq:derivative-defs}, taking $\theta=b$
and using $U'(s^*)=0$ gives
$\partial_bU'(s^*)=(\gamma+1)A+x^*A_G$.
Also, $F/p=u^*U-Q$ gives $A=-Q'(s^*)$.
By the quotient rule,
$A=(F(s^*)/p(s^*))(\psi-\bar r)$.
Suppose $A>0$, so $\psi>\bar r>r$.
Since $G(0)=0$ by
Lemma~\ref{lem:spectral}\ref{it:w} and
$\psi=-p'(s^*)/p(s^*)$, we have
\[
 p(s^*)A_G
 =(G\star h)'(s^*)+\psi(G\star h)(s^*)
 =\big((G'+\psi G)\star h\big)(s^*)>0.
\]
By Lemma~\ref{lem:spectral}\ref{it:w} and
$\psi>r$, we have $G'+\psi G>G'+rG>0$ on
$(0,\infty)$. The convolution is therefore
strictly positive at $s^*$ since $h\ge0$ on
$[0,s^*]$ and $h>0$ on $(0,\eta)$.

\ref{it:cov} We have
$\ell=(b^*)^2+\bar r>r\ge\pi^2/4>1$.
Taking $\theta=x$ and using $(h/p)'(s^*)=0$
and the formulas for $F'(s^*)$ and $F''(s^*)$
gives
\begin{equation}\label{eq:X}
 \partial_xU'(s^*)
 =\Big(\frac{F'-(b^*)^2F}{p}\Big)'(s^*)
 =\frac{F(s^*)}{p(s^*)}
 \sum_n\pi_n(r_n+(b^*)^2)(r_n-\psi).
\end{equation}
Combining \eqref{eq:X} with the expression
for $A$ in part~\ref{it:var} gives
\begin{equation}\label{eq:spectral-sums}
\begin{aligned}
 \frac{p(s^*)}{F(s^*)}
 \big(\partial_xU'(s^*)+\ell A\big)
 &=\sum_n\pi_n(r_n-\bar r)(r_n-\psi)\\
 &=\Cov_\pi(r_n+(b^*)^2,r_n-\psi)\\
 &=\sum_n\pi_n(r_n-\bar r)^2
 =(\log F)''(s^*)>0.
\end{aligned}
\end{equation}
The inequality is strict since $r_1\ne r_2$
and $\pi_1,\pi_2>0$.

\ref{it:bounds} Evaluating the formulas for
$\partial_xh$ and $\partial_bh$ at $s^*$ gives
\[
 U_x=-\ell\,\frac{F}{p}<0,\qquad
 U_b=(\gamma+1)\frac{F}{p}
 +x^*\frac{G\star h}{p}-(u^*)^2
 \le u^*(\gamma u^*+x^*R)\le 2s^*u^* .
\]
Here $0\le h\le u^*p$ on $[0,s^*]$, so
$F\le (u^*)^2p$ and $G\star h\le u^*pR$
at $s^*$. Moreover, $\gamma u^*+x^*R\le 2s^*$~by~%
\eqref{eq:area-bound}.
\end{proof}

\begin{remark}\label{rem:sonin}
Equation~\eqref{eq:spectral-sums} is the
discrete weighted analogue of the Chebyshev
inequality used in Section~\ref{sec:order}.
The choice of centring constants is due to Sonin
\cite[Ch.~IX, \S13, p.~246]{MPF1993}.
\end{remark}

\Needspace{9\baselineskip}
\begin{proof}[Proof of
Proposition~\ref{prop:slopes}]
Fix $d>0$ and suppose
$H(\bar s;\bar b,\bar x)\le0$ for some
$\bar s>0$ and $\bar b,\bar x\ge0$.
Let $(s^*,b^*,x^*)$ be the maximiser of
$\mathcal J$ on $\mathcal E$ constructed in
the proof of Lemma~\ref{lem:maximiser}.

\emph{Derivatives at the maximiser.}
At $(s^*,b^*,x^*)$, \eqref{eq:contact} and
Lemma~\ref{lem:derivatives}\ref{it:bounds} give
\[
 H=0,\qquad U_x<0,\qquad U_b\le 2s^*U<CU,
\]
where the strict upper bound on $U_b$ follows
from $U>0$ and $2s^*\le 2(Y/\delta)^2<C$.
Differentiating $\mathcal J=e^{-Cb}U$ now gives
\[
 \mathcal J_s=e^{-Cb^*}H=0,\qquad
 \mathcal J_x=e^{-Cb^*}U_x<0,\qquad
 \mathcal J_b=e^{-Cb^*}(U_b-CU)<0.
\]
For sufficiently small $\varepsilon\ge0$,
consider
\[
 (s^*,b^*,x^*-\varepsilon)
 \quad\text{if }x^*>0,\qquad
 (s_\varepsilon,b^*-\varepsilon,x^*)
 \quad\text{if }b^*>0,
\]
where
\[
 s_\varepsilon:=s^*\left(
 \frac{b^*+\delta}{b^*+\delta-\varepsilon}
 \right)^2,\qquad s'_0=\frac{2s^*}{b^*+\delta}.
\]
Along each path,
$(b+\delta)\sqrt s=(b^*+\delta)\sqrt{s^*}$.
By \eqref{eq:ratios} and
Lemma~\ref{lem:spectral}\ref{it:smooth},
the chain rule gives the respective right
derivatives of $\mathcal J$ at $\varepsilon=0$
\[
 -\mathcal J_x>0,\qquad
 s'_0\mathcal J_s-\mathcal J_b
 =-\mathcal J_b>0.
\]
Thus, along each such path,
$\mathcal J>\mathcal J(s^*;b^*,x^*)$ for all
sufficiently small $\varepsilon>0$.
By maximality, these points lie outside
$\mathcal E$, so $H>0$ there.
Since $H=0$ at the maximiser,
\[
\begin{aligned}
 \left.\frac{\dd}{\dd\varepsilon}
 H(s^*;b^*,x^*-\varepsilon)
 \right|_{\varepsilon=0^+}
 &=-H_x\ge0 &&\text{if }x^*>0,\\
 \left.\frac{\dd}{\dd\varepsilon}
 H(s_\varepsilon;b^*-\varepsilon,x^*)
 \right|_{\varepsilon=0^+}
 &=s'_0H_s-H_b\ge0 &&\text{if }b^*>0.
\end{aligned}
\]
Using $H_s\le0$ from \eqref{eq:contact}, we get
\begin{equation}\label{eq:contact-direction}
 H_x(s^*;b^*,x^*)\le0\quad\text{if }x^*>0,\qquad
 H_b(s^*;b^*,x^*)\le
 \frac{2s^*}{b^*+\delta}H_s(s^*;b^*,x^*)\le0
 \quad\text{if }b^*>0.
\end{equation}

\emph{Excluding $x^*>0$.}
Suppose $x^*>0$ and recall that $r>0$ is the
smallest gamma rate in \eqref{eq:sum}.
Then $H_x\le0$ by \eqref{eq:contact-direction}, and,
with the notation of \eqref{eq:derivative-defs},
Lemma~\ref{lem:derivatives}\ref{it:cov}
gives $A>0$. By part~\ref{it:var},
$\psi>r$, $A_G>0$ and
$H_b=(\gamma+1)A+x^*A_G>0$, forcing $b^*=0$
by \eqref{eq:contact-direction}.
Next, since $b^*=0$, \eqref{eq:ident} gives
$\widehat G(0)=1$ and $zL^2=1-\widehat G$.
Thus $\overline G(t):=\int_t^\infty G(v)\dd v$
has Laplace transform $L^2$, so
$pQ=\overline G\star p$ by uniqueness of Laplace
transforms and continuity.
Since, by Lemma~\ref{lem:spectral}\ref{it:w},
$t\mapsto e^{rt}G(t)$ is increasing on
$[0,\infty)$, so $G(t+v)\ge e^{-rv}G(t)$
for $t,v\ge0$ and $r>0$, we have
\[
 \overline G(t)=\int_0^\infty G(t+v)\dd v
 \ge G(t)\int_0^\infty e^{-rv}\dd v
 =\frac{G(t)}{r},\qquad t\ge0.
\]
Convolving $G\le r\overline G$ with $p$ and
dividing by $p(s)>0$ gives $R(s)\le rQ(s)$
for every $s>0$.
Since $\overline G(0)=1$ and $\overline G'=-G$,
\[
 Q'(s^*)=1-R(s^*)+\psi Q(s^*)
 \ge1+(\psi-r)Q(s^*)>0,
\]
contradicting $A=-Q'(s^*)>0$. Hence $x^*=0$.

\emph{The case $x^*=0$.}
By \eqref{eq:transforms} and \eqref{eq:ident},
\[
 -P_b=(\gamma L+xD^{-2})P,
 \qquad z\ge0,\quad b,x\ge0.
\]
Taking the inverse Laplace transform gives
$-p_b=\gamma\mathcal K\star p+xG\star p$,
hence
\[
 -\partial_b\log p=\gamma U+xR,
 \qquad s>0,\quad b,x\ge0.
\]
Equations~\eqref{eq:transforms} and
\eqref{eq:ident} also yield
\[
 2zP_z=-\gamma(\Psi-bL)P=\gamma P_x-bP_b,
 \qquad z\ge0,\quad b\ge0,\quad x=0.
\]
Since $-2zP_z$ is the Laplace transform of
$2(sp)'$, we get
\begin{equation}\label{eq:scaling}
 2s\,\partial_s\log p+\gamma\,\partial_x\log p
 -b\,\partial_b\log p=-2,
 \qquad s>0,\quad b\ge0,\quad x=0.
\end{equation}
Differentiating $-\partial_b\log p=\gamma U+xR$
with respect to $s$ gives
\begin{equation}\label{eq:mixed-log-p}
 -\partial_s\partial_b\log p=\gamma H+xR',
 \qquad s>0,\quad b,x\ge0.
\end{equation}
Applying $\partial_s\partial_b$ to both sides
of \eqref{eq:scaling} and using
\eqref{eq:mixed-log-p} yields
\[
 bH_b-2sH_s-H=\gamma H_x+R',
 \qquad s>0,\quad b\ge0,\quad x=0.
\]
By \eqref{eq:contact}, $H(s^*;b^*,0)=0$, so the
preceding identity implies
\begin{equation}\label{eq:dil}
 b^*H_b(s^*;b^*,0)-2s^*H_s(s^*;b^*,0)
 =\gamma H_x(s^*;b^*,0)+R'(s^*;b^*,0).
\end{equation}
If $b^*=0$, \eqref{eq:area-bound} holds
with equality, giving $H(s^*;0,0)=2/\gamma>0$,
contrary to \eqref{eq:contact}. Thus $b^*>0$.
With $A$ and $\ell$ defined by
\eqref{eq:derivative-defs} and \eqref{eq:ell},
Lemma~\ref{lem:derivatives}\ref{it:cov} gives
\begin{equation}\label{eq:hx-plus-ell-a}
 \ell>1,\qquad H_x(s^*;b^*,0)+\ell A>0.
\end{equation}
Since, by \eqref{eq:contact-direction} and
Lemma~\ref{lem:derivatives}\ref{it:var},
$A=H_b(s^*;b^*,0)/(\gamma+1)\le0$,
\eqref{eq:hx-plus-ell-a} implies
\begin{equation}\label{eq:hx-plus-a}
 H_x(s^*;b^*,0)+A\ge H_x(s^*;b^*,0)+\ell A>0.
\end{equation}
Since $\delta=\gamma/(\gamma+1)$,
Lemma~\ref{lem:derivatives}\ref{it:var} gives
$\delta H_b(s^*;b^*,0)=\gamma A$.
Combining \eqref{eq:contact-direction} and
\eqref{eq:dil}, we obtain
\begin{equation}\label{eq:zero-contradiction}
 0\ge (b^*+\delta)H_b(s^*;b^*,0)
 -2s^*H_s(s^*;b^*,0)=R'(s^*;b^*,0)
 +\gamma\big(H_x(s^*;b^*,0)+A\big)>0,
\end{equation}
where the strict inequality follows from
\hyperlink{proof-R}{Step~1} and
\eqref{eq:hx-plus-a}. The contradiction in
\eqref{eq:zero-contradiction} completes the proof.
\end{proof}

\Needspace{13\baselineskip}
\section{Auxiliary results for the CIR process}
\label{app:spectral}
\setcounter{equation}{0}
\renewcommand{\theequation}{B.\arabic{equation}}
\renewcommand{\theHequation}{B.\arabic{equation}}

We use the notation of
\eqref{eq:transforms}--\eqref{eq:ratios}.
Fix $d>0$ and $b,x\ge0$, and recall that
$\gamma=d/2$.

For $n\ge1$, let $\omega_n$ solve
$\omega\cot\omega=-b$ in
$[(n-\frac12)\pi,n\pi)$. On this interval
$\omega\cot\omega$ decreases strictly from
zero to $-\infty$, so the root is unique.
Set
\[
r_n:=\omega_n^2,\quad r:=r_1,\quad
k_n:=\frac{2r_n}{r_n+b+b^2},\quad
\nu_n:=(r_n+b^2)k_n.
\]
Define
\begin{equation}\label{eq:sum}
S:=\sum_{n\ge1}\Big(\Gamma_n+
\sum_{l=1}^{N_n}E_{nl}\Big),
\end{equation}
where $\Gamma_n\sim\operatorname{Gamma}(d/2,r_n)$
with rate $r_n$,
$N_n\sim\operatorname{Poisson}(x\nu_n/r_n)$ and
$E_{nl}\sim\operatorname{Exp}(r_n)$ are
independent.

\begin{lemma}\label{lem:roots}
The zeros of $D$ are $-r_n$, $n\ge1$, and
are simple. We have
\begin{equation}\label{eq:robin-product}
 \frac{D(z)}{1+b}=\prod_{n\ge1}(1+z/r_n),
 \qquad L(z)=\sum_{n\ge1}\frac{k_n}{z+r_n},
\end{equation}
where the product converges locally uniformly on
$\mathbb C$ and the series locally uniformly on
$\Re z>-r$.
\end{lemma}
\begin{proof}
For $z>0$, use Grebenkov~\cite[Table~2,
p.~\mbox{2130002-24}]{Grebenkov2021} with
$h_0=b$, $h_1=\infty$, $x=x_0=0$ and
$\sqrt z$ in place of his $z$. Then
$\alpha_n=\omega_n$, including in the
Neumann--Dirichlet case $b=0$.
Doubling the first sum gives the series
for $L$ in \eqref{eq:robin-product}.
His formula for $Z$ and \eqref{eq:transforms} give
$\partial_z\log D(z)=\sum_{n\ge1}(z+r_n)^{-1}$.
Integrating term by term from $0$ to $z$ and
using $D(0)=1+b$ gives the product in
\eqref{eq:robin-product}.
Since $\sum_n1/r_n<\infty$ and $k_n\le2$,
the product and series converge locally
uniformly on $\mathbb C$ and $\Re z>-r$,
respectively. Both identities extend to these
domains by analytic continuation, and the
product gives the stated simple zeros.
\end{proof}

\begin{remark}
In the uncorrelated Heston model, the rates
$r_n$ in \eqref{eq:sum} determine the locations
of the singularities characterised by
Lucic~\cite{Lucic2015Singularities}.
Conditioning on $I_T$ and using
\eqref{eq:joint} gives
\[
 \E[e^{\mathrm i uX_T}]=e^{b(\gamma+x)}
 P\!\left(b^2+\frac{cT^2}{2}
 (u^2+\mathrm i u)\right),\qquad u\in\R.
\]
By \eqref{eq:transforms} and
Lemma~\ref{lem:roots}, the analytic continuation
has singularities at $u=-\mathrm i q$, where
\[
 \frac{cT^2}{2}q(q-1)=b^2+r_n,\qquad n\ge1.
\]
In particular, the smallest rate $r=r_1$ used
in \appstep{1} determines both critical moments
of the stock price. Indeed, by
Corollary~\ref{cor:J-series} below, the
exponential moment $\E[e^{\eta J_1}]$ is
finite exactly for $\eta<b^2+r_1$. The first gamma
term forces divergence at the boundary, and
below it the product of the moments converges
since $k_n\le2$ and $\sum_n1/r_n<\infty$.
\end{remark}

\Needspace{7\baselineskip}
\begin{lemma}\label{lem:spectral}
With $\Psi$ as in \eqref{eq:transforms}
and $\mathcal K$ as in
\eqref{eq:kernel-transforms}, the following
hold for all $d>0$ and $b,x\ge0$.
\begin{enumerate}
\setlength{\itemsep}{-3pt}
\item\label{it:kernel-series}
  For $t>0$ and $z\ge0$, we have
\begin{equation}\label{eq:kernel-series}
\mathcal K(t)=\sum_{n\ge1}k_ne^{-r_nt},\qquad
\Psi(z)-\Psi(0)=\sum_{n\ge1}\nu_n
\left(\frac1{r_n}-\frac1{z+r_n}\right).
\end{equation}
\item\label{it:smooth}
  $S$ in \eqref{eq:sum} has density
  $p/P(0)$, with $p>0$ on $(0,\infty)$.
  The zero extensions of $p$, $\mathcal K\star p$,
  $G\star p$ and $G$ are $C^\infty$ in
  $(t,b,x)\in\R\times[0,\infty)^2$.
\item\label{it:w}
  The function $w(t):=e^{rt}G(t)$ satisfies
  $w(0)=0$ and $w'(t)>0$ for all $t>0$.
\end{enumerate}
\end{lemma}
\begin{proof}
By Lemma~\ref{lem:roots} and Tonelli's
theorem, the Laplace transform of
$\sum_n k_ne^{-r_nt}$ is $L(z)$. This proves the
first identity in \eqref{eq:kernel-series}.
For the second identity, substitute the series
for $L$ in $\Psi(z)=b+(z-b^2)L(z)$ and subtract
the value at zero. Since $\nu_n/r_n\le2$, the
resulting series also converges locally
uniformly on $\Re z>-r$.

In \eqref{eq:sum} put
$C_n:=\sum_{l=1}^{N_n}E_{nl}$. Since
$r_n\ge(n-\tfrac12)^2\pi^2$ and
$\nu_n\le2r_n$, we have
$\E S=\sum_n(\gamma/r_n+x\nu_n/r_n^2)<\infty$.
For $\Re z\ge0$, using the principal branch
for each gamma factor,
\[
 \E[e^{-z\Gamma_n}]=(1+z/r_n)^{-\gamma},
 \qquad
 \E[e^{-zC_n}]=\exp\left\{
 x\nu_n\left(\frac1{z+r_n}-\frac1{r_n}\right)
 \right\}.
\]
Let $Y_n\sim\operatorname{Gamma}(2,r_n)$ be
independent and put $Y:=\sum_nY_n$. Multiplying
the transforms and using
\eqref{eq:robin-product} and
\eqref{eq:kernel-series} gives
\begin{equation}\label{eq:gamma-laws}
 \E[e^{-zS}]=\frac{P(z)}{P(0)},\qquad
 \E[e^{-zY}]=\frac{(1+b)^2}{D(z)^2},
 \qquad \Re z\ge0.
\end{equation}

\Needspace{10\baselineskip}
\emph{Smoothness.}
For $\Re z>-r$, \eqref{eq:robin-product} gives
$\log D(z)=\log(1+b)+\sum_{n\ge1}\log(1+z/r_n)$,
where the logarithms on the right are principal.
This branch of $\log D$ is real on the
positive axis.
On $z=\mathrm i u$ the first $N$ factors in
\eqref{eq:robin-product} give
$|D(z)|\ge c_N(1+|u|)^N$ for every $N\ge1$,
uniformly in $b$, since $r_n\le n^2\pi^2$
and all factors have modulus at least one.
Also $|L(z)|\le L(0)\le1$ and
$\Re\Psi(z)\ge\Psi(0)=b/(1+b)\ge0$.
Since $\gamma>0$, \eqref{eq:ident} shows that
\[
 P,\qquad LP,\qquad D^{-2}P,\qquad D^{-2}
\]
and all their mixed $b,x$ derivatives decay
faster than any power of $|u|$, locally
uniformly in $b,x$. Indeed, each derivative
retains the factor $P$ or $D^{-2}$, and the
remaining factors grow at most polynomially.
By Fourier inversion, \eqref{eq:gamma-laws}
gives the densities $p/P(0)$ and $(1+b)^2G$
of $S$ and $Y$, respectively.
By \eqref{eq:kernel-transforms} and the
convolution theorem, the inverse Fourier
transforms of $LP$ and $D^{-2}P$ on
$z=\mathrm i u$ are $\mathcal K\star p$ and
$G\star p$, respectively. Both convolutions
are continuous since $p$ is bounded and
continuous and $\mathcal K,G\in L^1(\R)$.
Dominated convergence permits differentiation
under the Fourier integrals in $t,b,x$,
including right derivatives at the boundary.
This gives the smooth zero extensions in
part~\ref{it:smooth}.

\Needspace{6\baselineskip}
\emph{Positivity.}
Choose an integer $M$ with $M\gamma>1$ and put
$T_M:=\sum_{n=1}^M\Gamma_n$ and $W:=Y-Y_1$.
As in Lucic~\cite[proof of Lemma~A.2,
pp.~14--15]{LucicRevisited}, $T_M$ has a bounded
continuous density $f$ positive on $(0,\infty)$,
and both $S-T_M$ and $W$ have zero in their
support. Indeed, each can be written as a
convergent sum $\sum_n X_n$ of independent
nonnegative variables with zero in their
support. For $\varepsilon>0$ choose $N$ with
$\Prob(\sum_{n>N}X_n<\varepsilon/2)>0$,
since the tails tend to zero almost surely.
By independence,
\[
 \Prob\Big(\sum_n X_n<\varepsilon\Big)
 \ge\Prob\Big(\sum_{n>N} X_n<\varepsilon/2\Big)
 \prod_{n\le N}\Prob(X_n<\varepsilon/(2N))>0.
\]
Thus $p(t)/P(0)=\E[f(t-(S-T_M))]>0$ for $t>0$.

Convolution with the density of $Y_1$ gives
$w(t)=r^2\E[e^{rW}(t-W)^+]/(1+b)^2$, so
$w(0)=0$. Also $w(t)=O(t)$ as $t\to\infty$,
since $\E e^{rW}=\prod_{n\ge2}(1-r/r_n)^{-2}$
is finite by $\sum_n1/r_n<\infty$.
Since $W$ contains the independent summand
$Y_2$, it has no atoms. Thus dominated
convergence gives
\[
 w'(t)=\frac{r^2}{(1+b)^2}
 \E[e^{rW}\one_{\{W<t\}}]>0,\qquad
 t>0.\qedhere
\]
\end{proof}

\Needspace{10\baselineskip}
\begin{corollary}\label{cor:J-series}
For $d>0$ and $b,x\ge0$, we have
\[
 J_1=\frac{I_T}{cT^2}\eqlaw
 \sum_{n\ge1}\Big(\Gamma'_n+
 \sum_{l=1}^{N'_n}E'_{nl}\Big),
\]
where $\Gamma'_n$ has gamma law with shape
$\gamma=d/2$ and rate $r_n+b^2$,
$N'_n\sim\operatorname{Poisson}(xk_n)$ and
$E'_{nl}\sim\operatorname{Exp}(r_n+b^2)$,
all independent. Equivalently, multiplying the
$n$th summand by $2(r_n+b^2)$ gives a
noncentral $\chi^2_d$ variable of noncentrality
$2xk_n$.
\end{corollary}
\begin{proof}
The series has finite mean
$\sum_n(\gamma+xk_n)/(r_n+b^2)$ since
$k_n\le2$ and $\sum_n1/r_n<\infty$.
By \eqref{eq:joint} at $\vartheta=0$,
\eqref{eq:robin-product} and
\eqref{eq:kernel-series}, for $z\ge0$,
\[
 \E[e^{-zJ_1}]
 =\frac{P(z+b^2)}{P(b^2)}
 =\prod_{n\ge1}\left[
 \Big(\frac{r_n+b^2}{r_n+b^2+z}\Big)^\gamma
 \exp\Big(-\frac{xk_nz}{r_n+b^2+z}\Big)
 \right].
\]
Here $\nu_n=(r_n+b^2)k_n$, so the $n$th
factor is the Laplace transform of the
$n$th summand. Uniqueness of the Laplace
transform gives the assertion.
\end{proof}

\Needspace{12\baselineskip}
\begin{proof}[\hypertarget{proof-regular}%
{Proof} of Lemma~\ref{lem:regular}]
Fix $0<\delta<T$. We use negative moments of
$I_\delta$ to control the weights in
\eqref{eq:bayes} near $i=0$ and an exponential
lower bound on the upper tail of $I_t$ to
prove the linear growth bound.

\emph{Negative moments.} For $0<t\le T$, apply
Corollary~\ref{cor:J-series} with $T$ replaced
by $t$, $b=\kappa t/2$ and $x=v_0/(ct)$. It gives
$I_t/(ct^2)$ in law as a sum of independent
nonnegative terms including
$\Gamma'_n\sim\operatorname{Gamma}(d/2,r_n+b^2)$,
where $\pi^2/4\le r_n<n^2\pi^2$.
In this representation, for every $M\ge1$,
\[
 (M^2\pi^2+b^2)\frac{I_t}{ct^2}
 \ge\sum_{n=1}^M(r_n+b^2)\Gamma'_n
 \sim\operatorname{Gamma}(Md/2,1).
\]
Taking $t=\delta$ and $Md/2>p$ gives
$\E[I_\delta^{-p}]<\infty$ for every $p>0$.

\emph{Continuity and Lipschitz bound.}
In \eqref{eq:bayes} at $\alpha=1$, write
the numerator as $\E[V_tw_{1,k}(I_t)]$ and
use $w_{1,k}(i)=i^{-1/2}e^{-k^2/(2i)-i/8}$.
The bounds below also justify this formula at
$k=0$. Fix $R>0$. For $t\in[\delta,T]$ and
$|k|\le R$, the weight and its $k$-derivative
are bounded by $I_\delta^{-1/2}$ and
$RI_\delta^{-3/2}$, respectively, since
$I_t\ge I_\delta$. The bounds are integrable
after multiplication by $\sup_{s\le T}V_s$,
by Cauchy--Schwarz and the CIR moment bound
\cite[Eq.~(9)]{LucicRevisited}. Path continuity
and dominated convergence give joint continuity
and a continuous $k$-derivative for both
expectations. By the CIR transition law
\cite[Eq.~(45)]{LucicRevisited}, $V_t>0$ almost
surely at each $t>0$.
Both expectations are positive. On
$[\delta,T]\times[-R,R]$ the continuous
denominator has a positive minimum. The
quotient rule therefore gives a uniform
Lipschitz bound in $k$ on
$[\delta,T]\times[-R,R]$.

\emph{Growth.} Put $q:=1+|k|$ and take
$t\in[\delta,T]$. The gamma variable
$ct^2\Gamma'_1$ has shape $d/2$ and rate
$(r_1+b^2)/(ct^2)$, bounded above and away
from zero on $[\delta,T]$. Its density gives
probability at least $c_1e^{-C_1q}$ of lying
in $[q,2q]$. The remaining sum is independent
of $\Gamma'_1$ and has mean at most
$\E I_t\le\E I_T$. By Markov's inequality
it is at most $2\E I_T$ with probability
at least $1/2$. Thus $I_t$ lies in
$[q,2q+2\E I_T]$ with probability at least
$c_1e^{-C_1q}/2$. On this interval the weight
is at least $c_2q^{-1/2}e^{-C_2q}$,
so $\E[w_{1,k}(I_t)]\ge c_3e^{-C_3q}$
with constants uniform on $[\delta,T]\times\R$.

\Needspace{7\baselineskip}
The CIR transition law gives
$\sup_{t\in[\delta,T]}\E[e^{2hV_t}]<\infty$
for sufficiently small $h>0$. Cauchy--Schwarz
and $w_{1,k}(I_t)^2\le I_\delta^{-1}$ thus
bound $\E[e^{hV_t}w_{1,k}(I_t)]$ uniformly.
Jensen's inequality under the probability
measure with density
$w_{1,k}(I_t)/\E[w_{1,k}(I_t)]$ yields
\[
\lambda(t,k)\le\frac1h\log
\frac{\E[e^{hV_t}w_{1,k}(I_t)]}
     {\E[w_{1,k}(I_t)]}
  \le C_\delta(1+|k|).\qedhere
\]
\end{proof}

\Needspace{13\baselineskip}
\begin{proof}[\hypertarget{proof-log-concavity}%
{Proof} of the assertions in
Remark~\ref{rem:cir-ratios}]
Put $s:=i/(cT^2)$. By \eqref{eq:j-density},
$f_T(i)$ is proportional to $e^{-b^2s}p(s)$.
Thus $f_T$ is log-concave if and only if $p$ is. The density ratios
in Remark~\ref{rem:cir-ratios} arise from
\[
\frac{p(s-y)}{p(s)}=e^{-b^2 y}
\frac{f_T(i-cT^2y)}{f_T(i)},\qquad i,y>0.
\]
For $d\ge2$, write $S_n$ for the $n$th
summand in \eqref{eq:sum}.
By the Poisson mixture formula
\cite[Eqs.~(3.1)--(3.2)]{FR}, each $2r_nS_n$
has a noncentral $\chi^2_d$ law with
noncentrality $2x\nu_n/r_n$.
By \cite[Proposition~3.8(i)]{FR}, each $S_n$
has a log-concave density. Since convolution
preserves log-concavity
\cite[Proposition~2.1]{FR}, so do the partial
sums. The first two summands together have
a bounded continuous
density, so conditioning on the remaining
summands and applying dominated convergence
gives pointwise convergence of these densities
to $p/P(0)$, implying that $p$ is log-concave.
For every $\tau\ge0$, \eqref{eq:weighted-p}
gives $\widetilde p_\tau
=(e^{\tau\cdot}p)\star \one_{[0,\infty)}$,
which is log-concave by the same convolution
property.

For $0<d<2$ take $x=0$, fix $b\ge0$ and put
$g(s):=e^{rs}p(s)$. By the gamma expansion
\eqref{eq:sum} and the simple zero of $D$
at $-r$,
\[
 \int_0^\infty e^{-\varepsilon s}g(s)\dd s
 =D(-r+\varepsilon)^{-d/2}
 \sim C\varepsilon^{-d/2}\qquad
 (\varepsilon\downarrow0),\qquad C>0 .
\]
Indeed, for $0<\varepsilon<r$ we may take
exponential moments at $r-\varepsilon$ in
the gamma sum by monotone convergence, since
$\sum_n1/r_n<\infty$ ensures convergence of
the product.
If $\log g$ were concave, a negative secant
slope would imply at least exponential decay
at infinity, so the integral would remain
bounded as $\varepsilon\downarrow0$.
If all secant slopes were nonnegative, the
integral would be at least
$g(1)e^{-\varepsilon}/\varepsilon$.
Both alternatives contradict the asymptotic
relation since $0<d/2<1$.
Thus $g$ fails to be log-concave, and so
does $p$ since $\log g(s)=\log p(s)+rs$.
By continuity in $x$ (Lemma~\ref{lem:spectral}),
we see that a strict violation of the
log-concavity inequality at $x=0$ holds for
all sufficiently small $x>0$. Thus $f_T$
fails to be log-concave for all sufficiently
small $v_0>0$.

For the same $d,b$ and $x=0$, this argument
also shows why the tilt range in
Lemma~\ref{lem:tilt}\ref{it:tilt} cannot
be extended in general. For $\tau>r$, put
$a_\tau:=\tau-r$ and
$g_\tau(s):=e^{-a_\tau s}\widetilde p_\tau(s)$.
By \eqref{eq:weighted-p}, $g_\tau$ is the
convolution of $g$ with $e^{-a_\tau s}$ on
the positive half-line, so
\[
 \int_0^\infty e^{-\varepsilon s}g_\tau(s)\dd s
 =\frac{D(-r+\varepsilon)^{-d/2}}
        {a_\tau+\varepsilon}
 \sim\frac{C}{a_\tau}\varepsilon^{-d/2}
 \quad(\varepsilon\downarrow0).
\]
The same secant-slope argument rules out
log-concavity of $g_\tau$, and hence of
$\widetilde p_\tau$.
\end{proof}

\Needspace{2.6\baselineskip}
\paragraph*{Acknowledgements.}
The author thanks Damiano Brigo,
Parviz Rakhmonov, David Itkin, Alex Tse and
Tudor-Florin R\^ap\u{a}-B\u{a}lan for
stimulating discussions on Gatheral's conjecture
and the CIR monotonicity problem.

\Needspace{9\baselineskip}
\section*{Declaration on the use of generative AI}

The author used OpenAI's ChatGPT and Anthropic's Claude during the development
and preparation of this paper. In discussions with ChatGPT, the author proposed
using the Duhamel identity and the Chebyshev monotonicity argument. ChatGPT assisted
in developing the comparison argument, exploring and checking the proof of CIR
monotonicity in Appendix~\ref{app:mono}, and deriving the strict call-price inequality
in Corollary~\ref{cor:heston}. The author used
Claude to check the mathematical arguments and
streamline the presentation.
The CIR monotonicity problem was also explored
using \href{https://kogaion-lab.com}{Kogaion}.
None of its output was used in this paper.
The author takes full responsibility for verifying the proofs and for all mathematical
judgements and conclusions in this paper.

\IfFileExists{weighted_step2_bibliography.tex}
  {\begingroup
\linespread{0.95}
\endgroup
 
}
  {\PackageWarningNoLine{Manuscript}{Bibliography file weighted_step2_bibliography.tex missing}}
\end{document}